\documentclass[a4paper,11pt]{article}
\usepackage{jinstpub} 
\usepackage{lineno}
\usepackage{subcaption}
\usepackage{multirow}
\usepackage{siunitx}

\DeclareSIUnit{\momentumc}{\ensuremath{c}}
\DeclareSIUnit{\pixelunit}{px}
\DeclareSIUnit{\dioptreunit}{D}
\DeclareSIUnit{\photoelectronunit}{\ensuremath{\mathrm{e}^{-}}}

\title{\boldmath Low-material-budget beam monitoring with optically read out GEMs}

\author[a]{F.M.~Brunbauer}
\author[a]{K.J.~Flöthner}
\author[b]{F.~Garcia}
\author[a]{D.~Janssens}
\author[a]{L.~Lazek}
\author[a]{M.~Lisowska}
\author{D.~Munoz\footnote{Formerly at C-RAD}}
\author[a,c]{H.~Müller}
\author{G.~Norberg\footnote{Formerly at C-RAD}}
\author[a]{E.~Oliveri}
\author[a,d]{D.~Pfeiffer}
\author[a]{L.~Ropelewski}
\author[d]{J.~Samarati}
\author[a]{L.~Scharenberg}
\author[a]{B.~Schönfelder}
\author[a]{M.~van Stenis}
\author[a]{R.~Veenhof}

\affiliation[a]{European Organization for Nuclear Research (CERN), CH-1211 Genève 23, Switzerland}
\affiliation[b]{Helsinki Institute of Physics, University of Helsinki, Finland}
\affiliation[c]{University of Bonn, Regina-Pacis-Weg 3, 53113 Bonn, Germany}
\affiliation[d]{European Spallation Source (ESS ERIC), P.O. Box 176, SE-22100 Lund, Sweden}

\emailAdd{florian.brunbauer@cern.ch}

\abstract{
Recording scintillation light emitted during electron avalanche multiplication in MicroPattern Gaseous Detectors (MPGDs) is a performant readout technique which can offer fine-grained representations of incident radiation. The approach has been used for event-by-event imaging and integrated imaging depending on the requirements of applications.
The low material budget enabled by gaseous detectors combined with the flexibility of the optical readout approach allows for beam monitoring detectors with minimal influence on passing particle beams. We describe the development of MPGD-based beam monitoring detectors using the optical readout technique to obtain high resolution 2D images of beam profiles. Detectors based on Gaseous Electron Multipliers for amplification are read out with a camera coupled via an angled mirror to reduce the material exposed directly to the passing beam. Thin foil components are used for the amplification structure as well as for other electrodes and beam windows to reduce the material budget to less than \SI{1}{mm} water-equivalent thickness.
Prototype beam monitoring detectors were characterised in high energy pion and muon beams as well as in proton beams at clinical energies. Accurate representations of beam profiles were obtained in agreement with reference beam monitors. For medical proton beams, the deposited dose as a function of water equivalent depth was recorded and shown to agree with reference values. In addition to integrated beam profiles of pion and muon beams, event-by-event imaging was demonstrated with high-frame-rate cameras coupled with high gain multi-GEM detectors. This allowed counting of muons in a \SI{150}{GeV} beam at the CERN SPS and a reconstruction of beam profiles from individually recorded muons interacting in the sensitive volume of the detector. Individual muon tracks were also used to measure the divergence and deflection of the beam, specifically as a result of particles traversing a strong magnetic field.
The demonstrated detector prototypes achieve mm-scale resolution for a wide range of beam energies and different particle types and demonstrate the possibility of low material budget beam monitoring. In combination with state-of-the-art cameras and gaseous amplification structures, a wide dynamic range can be covered from imaging of individual minimum ionising particles to integrated images of high-intensity beams.
}


\begin{document}

\maketitle

\flushbottom

\section{Introduction}
\label{sec:intro}

Optical readout of micropattern gaseous detectors (MPGDs) offers a high degree of flexibility in coupling scintillation light produced at an amplification stage to an imaging sensor. This requires the use of gases with a scintillating light emission spectrum matching the quantum efficiency of the imaging sensor or photon detection device. Carbon tetrafluoride (CF$_4$) exhibits strong visible light emission \cite{cf4GEMScintillation, cf4Scintillation} and is thus well suited for optical readout with conventional CCD or CMOS imaging sensors.

Lenses, mirrors or fibre optics may be used to guide light emitted during avalanche multiplication to a camera. This allows the magnification to be adjusted and the camera to be placed outside the path of incident radiation. 
This limits radiation exposure that could degrade the imaging sensor and minimises the material budget in the beam path, which can contain only components such as foil electrodes, gaseous electron multipliers (GEMs) and mirrors.
A setup with minimal material for the amplification stage and a mirror guiding light to a camera located away from the incident radiation path is therefore well suited for beam monitoring applications where minimal influence on the passing beam is required.

Scintillation light readout of MPGDs has been proposed and used for applications ranging from directional dark matter search \cite{cygnoExperiment} to Migdal effect searches \cite{migdalExperiment}. The optical readout approach has been realised with GEMs \cite{Fraga2001Optical} and Micromegas \cite{Brunbauer2020GlassMicromegas} and has been additionally used for gaseous detector development purposes \cite{Garcia2021, Utrobicic_2019}.

Optically read out MPGD-based detectors have previously been proposed for medical applications \cite{KLYACHKO2012271, Fujiwara2021}.
We report on the characterisation of a GEM-based beam monitoring detector prototype with a low material budget. The prototype was used in several particle beams, including medical proton beams with energies of order \SI{100}{\mega\electronvolt} and high-energy muon and pion beams with energies of order \SI{100}{\giga\electronvolt}. 2D dose deposition maps are recorded and can be used to provide information on beam uniformity. The linearity of the detector's response to varying beam intensities is characterised and used to extract deposited dose information from intensity maps.
Integrated beam intensity images are recorded for muon and pion beams, and event-by-event imaging is demonstrated for muon beams.
Finally, the spatial resolution of the detector is used to extract particle beam trajectories and quantify beam deflection in a magnetic field.

\section{Experimental methods}
\label{sec:setup}

\begin{figure}[h!]
\centering
\makebox[\linewidth]{\includegraphics[width=0.7\textwidth]{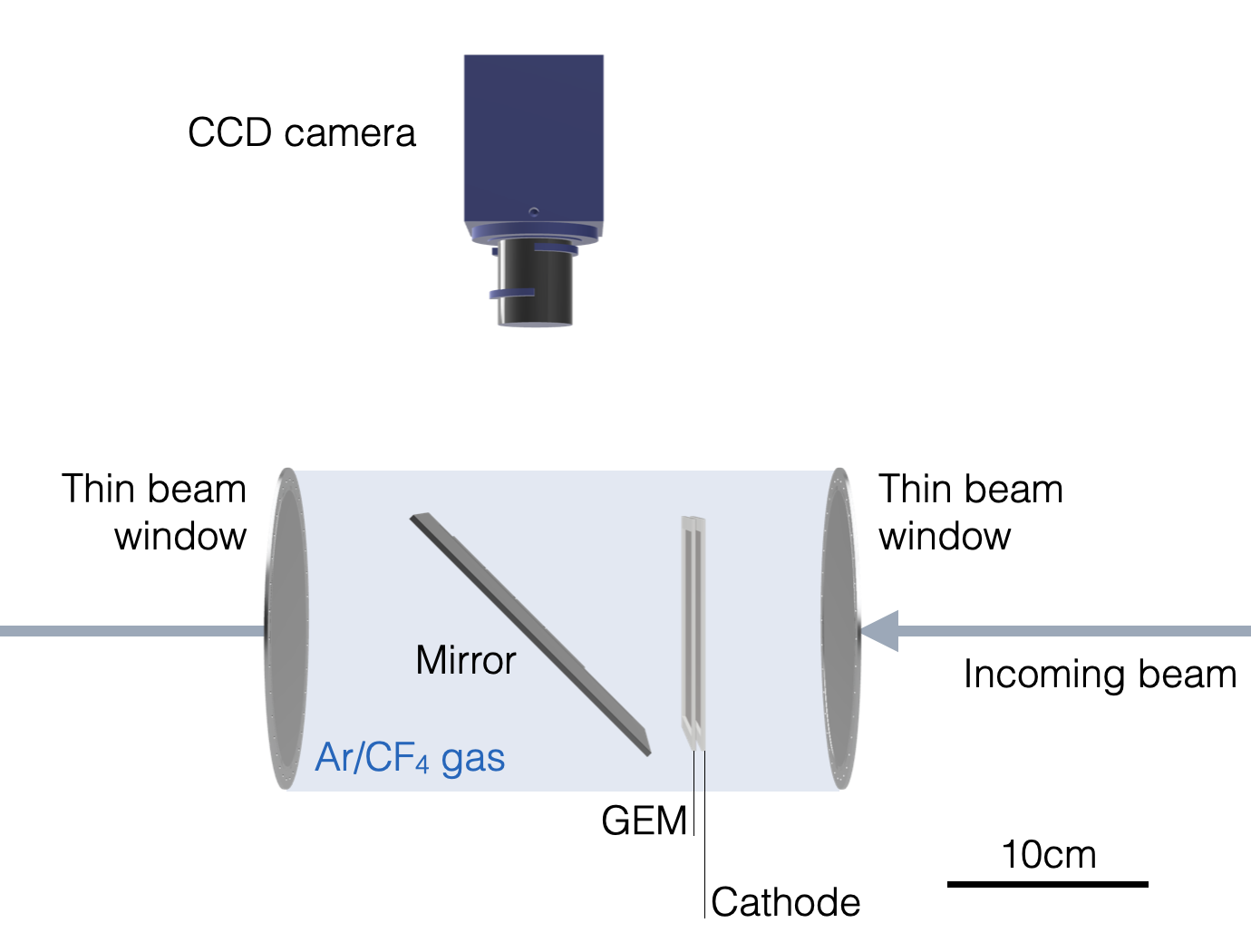}}
\caption{Detector setup with the cathode, GEM and mirror in the beam path and the CCD camera outside the detector vessel.}
\label{fig:setup}
\end{figure}

A prototype based on \SI{10}{\centi\metre} \(\times\) \SI{10}{\centi\metre} GEM foils with optical readout was used for beam profile monitoring as shown in figure \ref{fig:setup}. The detector featured a variable number of amplification stages ranging from one to five GEM foils depending on the required optical gain. Standard GEM foils based on copper-clad polyimide were used with an insulator thickness of \SI{50}{\micro\metre}, a hole diameter of \SI{70}{\micro\metre} and a hole pitch of \SI{70}{\micro\metre} \cite{SAULI1997531}. Potential differences in the range of \SIrange{300}{400}{\volt} were applied between the top and bottom electrodes of each GEM foil unless noted otherwise.

The detector stacks were assembled with a conversion gap \SI{1}{\centi\metre} thick, defined by a Cu cathode on a polyimide foil placed above the first GEM foil. No anode was placed below the last GEM foil, so secondary electrons were collected directly on the bottom electrode of the last amplification stage.

The detector was operated in an Ar/\(\mathrm{CF_4}\) mixture (\SI{80}{\percent} Ar and \SI{20}{\percent} \(\mathrm{CF_4}\)) at atmospheric pressure. The gas mixture was chosen to obtain visible scintillation light emission from \(\mathrm{CF_4}\), which is compatible with the spectral response of the employed cameras. \(\mathrm{CF_4}\) exhibits distinct scintillation bands in the UV and visible ranges with a strong visible scintillation band centred around \SI{630}{\nano\metre} \cite{cf4GEMScintillation}.

Optical readout was performed with two different cameras depending on the required speed and sensitivity.
A QImaging Retiga R6 CCD camera was used for integrated readout and high-resolution imaging. This camera has a resolution of \num{2688} \(\times\) \num{2200} pixels, supports hardware binning and has a low read noise of \SI{5.5}{\photoelectronunit}, but its frame rate is limited.

For faster readout, a Phantom S710 CMOS camera was used, which can achieve frame rates above \SI{7000}{\hertz} at a resolution of \SI{1}{\mega\pixelunit}. This streaming camera sends acquired frame data over multiple banks of CoaXPress links to frame grabber cards in the acquisition computer, which then assembles the frames for direct processing.

The cameras were placed outside the beam path to minimise the material budget along the beam axis and limit radiation exposure to the imaging sensors. The cameras were equipped with a lens with a focal length of \SI{25}{\milli\metre} and an aperture of \(f/\num{0.95}\), plus a close-up lens with an optical power of \SI[retain-explicit-plus=true]{+3}{\dioptreunit}.
A thin foil mirror made of Mylar \SI{20}{\micro\metre} thick, coated with \SI{100}{\nano\metre} of aluminium, was used to couple light from the GEM to the camera. The total material budget of the detector was approximately \SI{680}{\micro\metre} water-equivalent thickness (WET), or \SI{0.42}{\percent} of a radiation length.

Images were recorded with exposure times on the order of milliseconds for event-based imaging and seconds for integrated imaging. Averaged background images acquired with the same parameters were subtracted from recorded images to remove the baseline offset of pixel values and any contributions from ambient light leakage.

\section{Dose imaging of a proton pencil beam}
\label{sec:protonBeam}

\begin{figure}[h!]
\centering
\makebox[\linewidth]{\includegraphics[width=0.7\textwidth]{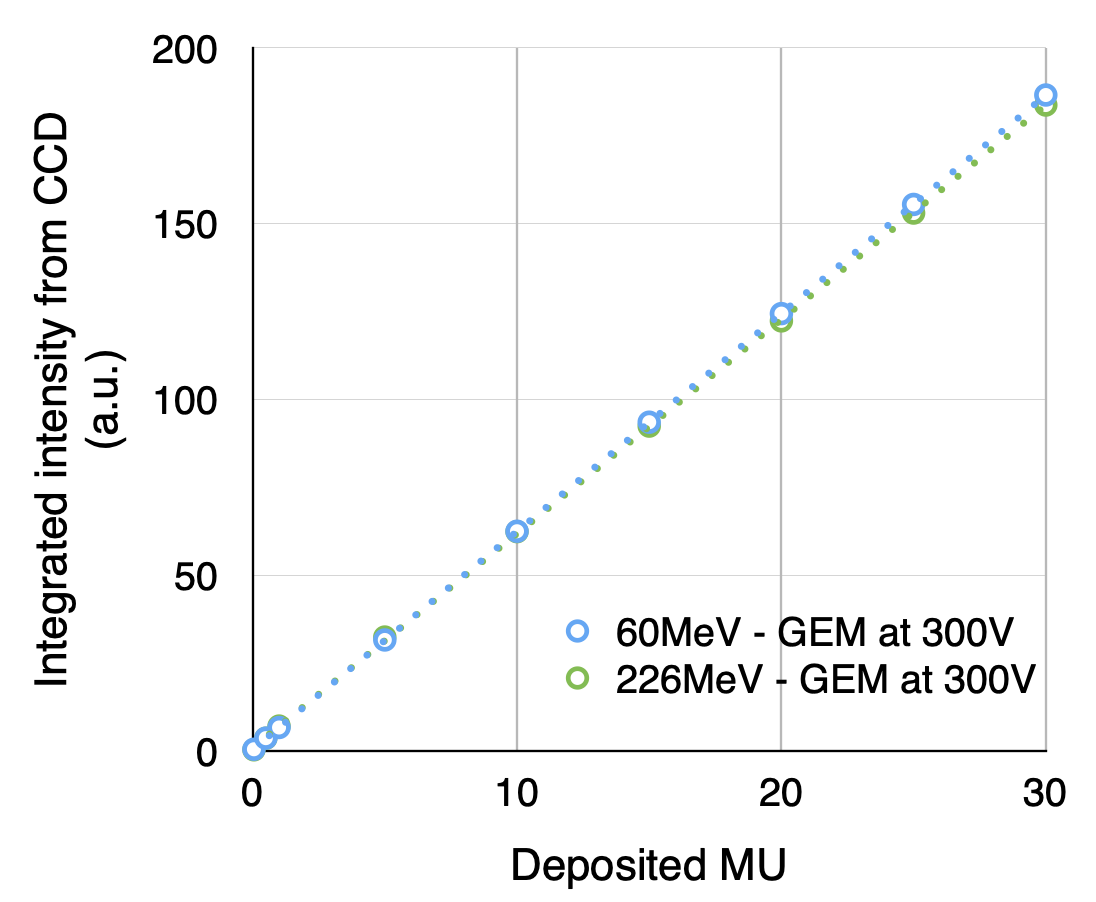}}
\caption{Linearity of the detector response, expressed as image intensity as a function of the dose in monitor units (MU).}
\label{fig:linearity}
\end{figure}

A single GEM foil was used as the amplification stage since the large energy deposited by typical proton pencil beams did not require high gain factors. The linearity of the detector response to different energy deposits was measured with proton beams at low and high energies, as shown in figure \ref{fig:linearity} with the GEM operated at \SI{300}{\volt}. The integrated CCD image intensity was directly proportional to the deposited dose, expressed in monitor units (MU) recorded by a reference ionisation chamber.

\begin{figure}[h!]
\centering
\makebox[\linewidth]{\includegraphics[width=0.7\textwidth]{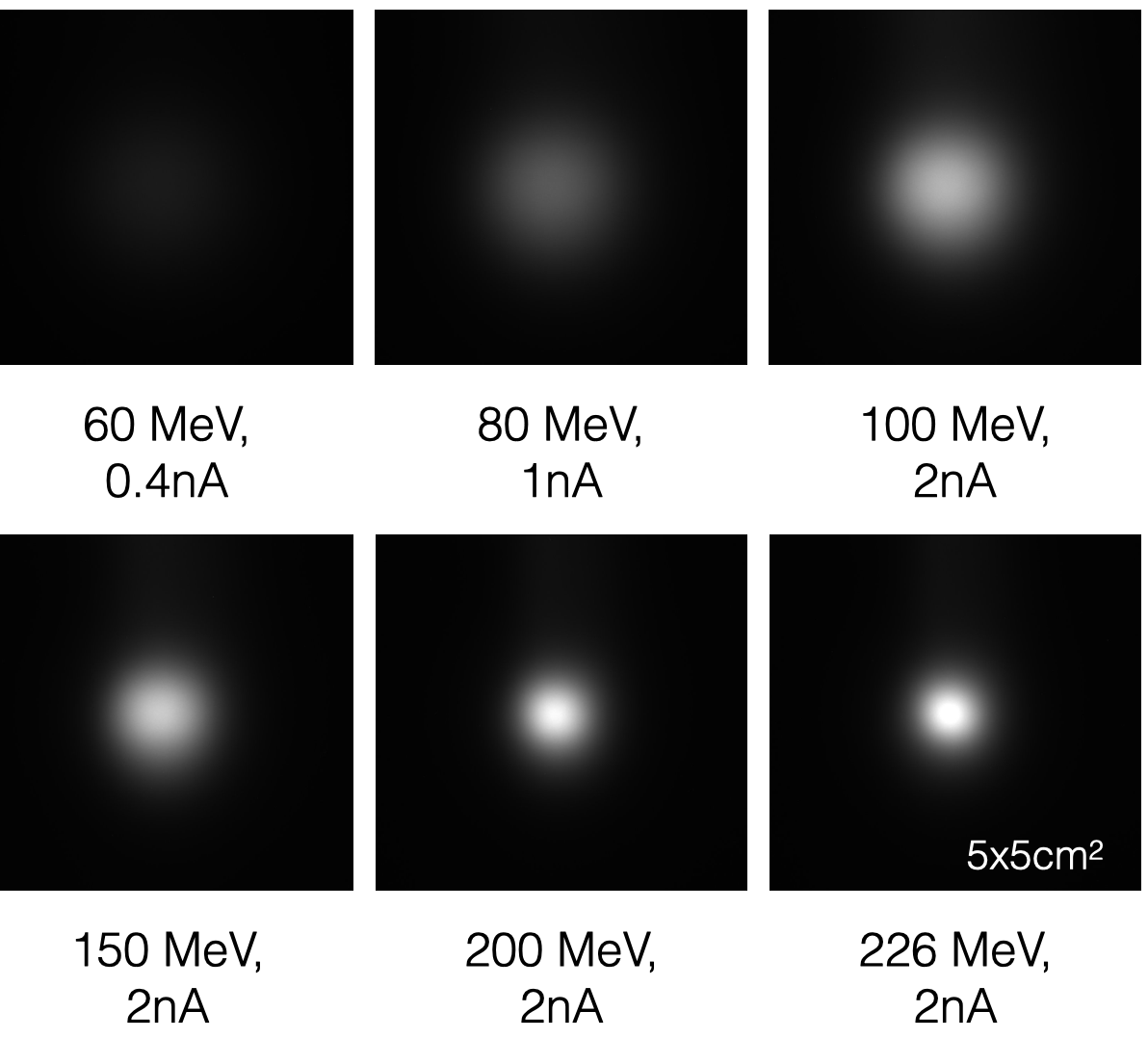}}
\caption{Beam profile maps at different beam energies.}
\label{fig:beamProfiles}
\end{figure}

\begin{figure*}[t!]
    \centering
    \begin{subfigure}[t]{0.5\textwidth}
        \centering
        \includegraphics[height=2in]{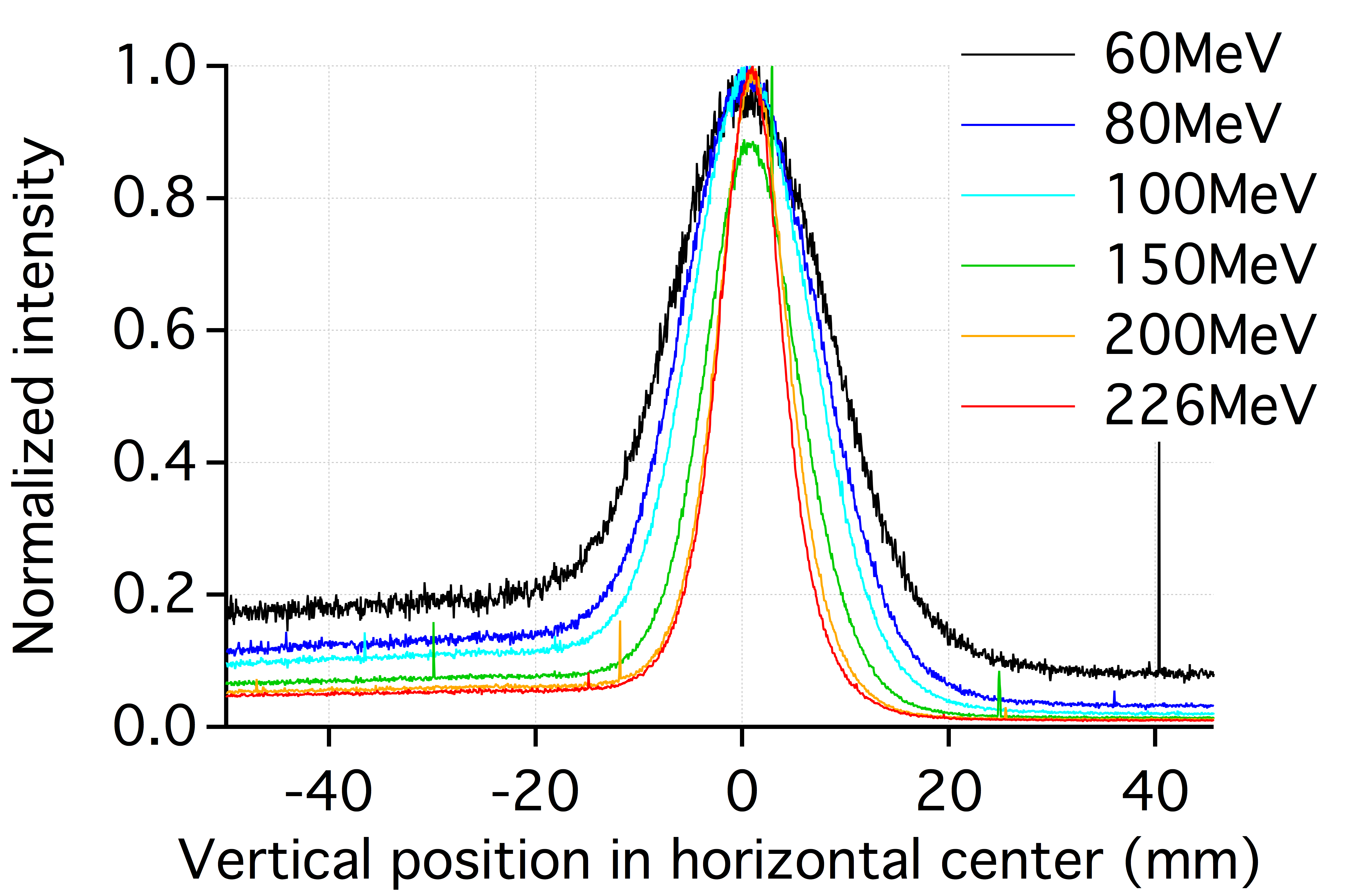}
        \caption{Vertical beam profiles}
    \end{subfigure}%
    ~
    \begin{subfigure}[t]{0.5\textwidth}
        \centering
        \includegraphics[height=2in]{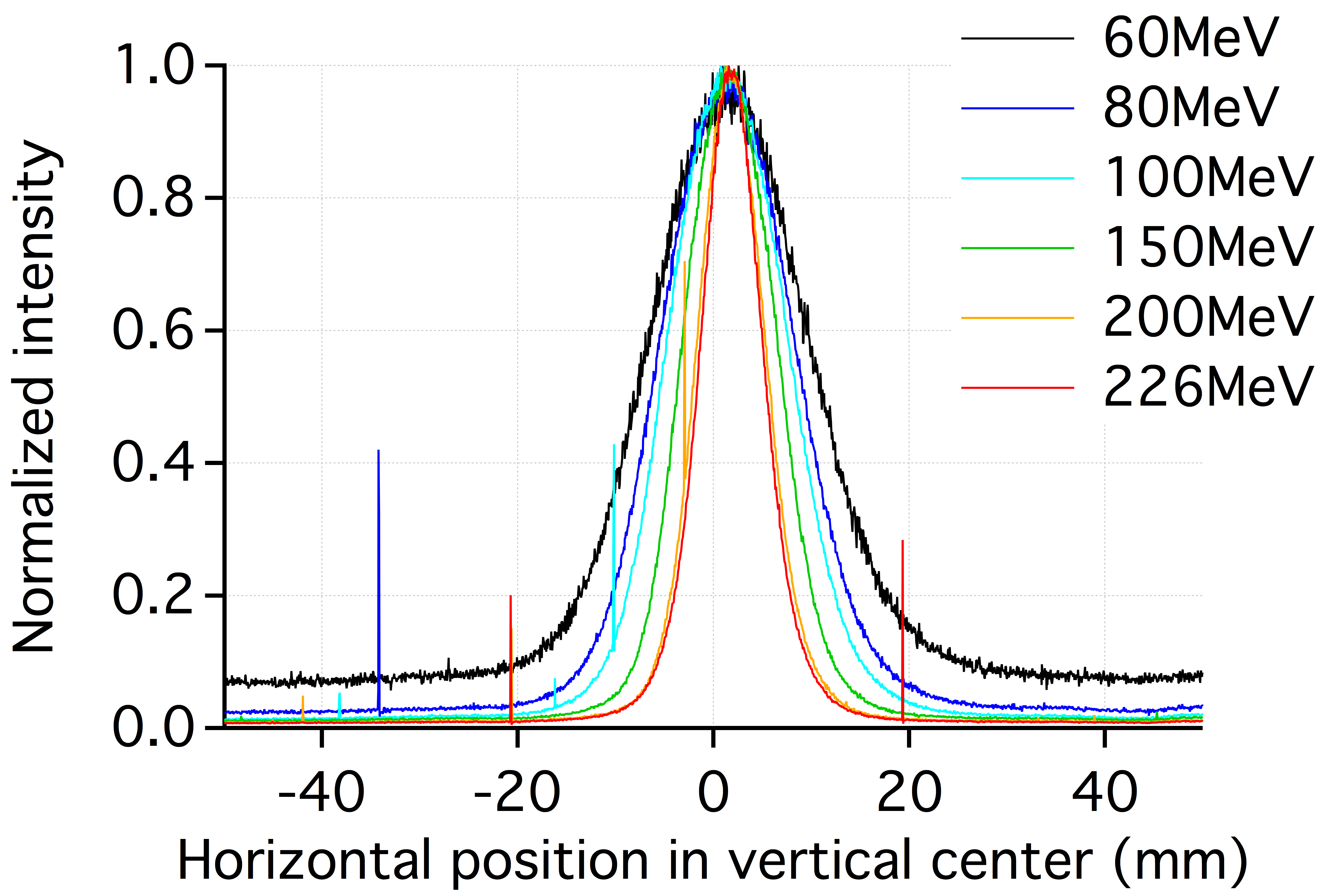}
        \caption{Horizontal beam profiles}
    \end{subfigure}
    \caption{Profiles of the proton pencil beam at different beam energies.}
    \label{fig:horVerProfiles}

\end{figure*}

The dependence of 2D profiles of the proton pencil beam on beam energy is shown in figure \ref{fig:beamProfiles} while horizontal and vertical line profiles extracted from the images are shown in figure \ref{fig:horVerProfiles}. The beams generally narrow at higher energies, consistent with expectations based on reference detector measurements.

A beam current of \SI{2}{\nano\ampere} was used at all energies except \SI{60}{\mega\electronvolt} and \SI{80}{\mega\electronvolt}, where the beam was stable only at lower currents of \SI{0.4}{\nano\ampere} and \SI{1}{\nano\ampere}, respectively.

The line profiles in figure \ref{fig:horVerProfiles} display a significant baseline shift at low vertical positions. No corresponding shift appears in the horizontal profiles. This feature is attributed to primary scintillation from the beam passing through the gas which can reach the camera after reflection by the mirror. This contribution may be minimised by separating the gas volume and keeping the mirror in a non-scintillating gas mixture or in a vacuum.
Additionally, individual hot pixels are seen in the line profiles and may arise from faulty pixels or stray particles striking the imaging sensor directly.

\begin{figure}[h!]
\centering
\makebox[\linewidth]{\includegraphics[width=0.7\textwidth]{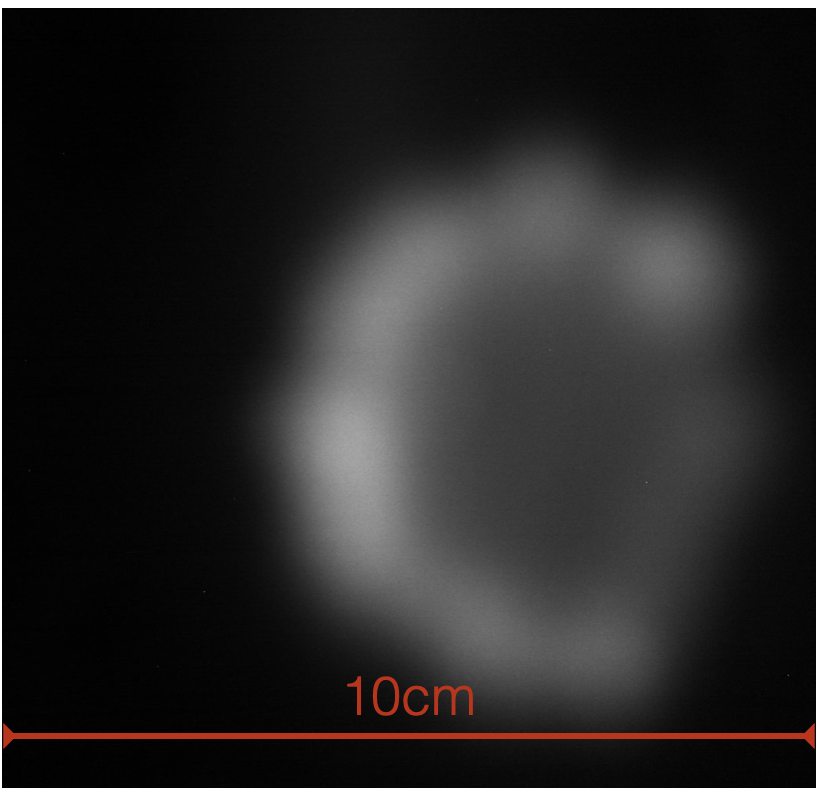}}
\caption{Treatment plan intensity map recorded with the optically read out dose imaging detector.}
\label{fig:scanMap}
\end{figure}

An example proton treatment plan was used to visualise the 2D dose imaging capabilities of the presented detector prototype. A single slice of a treatment plan is shown in figure \ref{fig:scanMap}. The deposited dose profile can be well visualised with a pixelated detector which avoids the ambiguities of reconstructing energy deposits from one-dimensional projections, as in detectors with strip readout.

The total dose deposited per treatment plan slice was determined from the sum of all pixel values of an integrated image for a given beam energy. The intensity reconstructed from acquired images showed good agreement with nominal dose values and reference measurements from an ionisation chamber.

\begin{figure}[h!]
\centering
\makebox[\linewidth]{\includegraphics[width=0.7\textwidth]{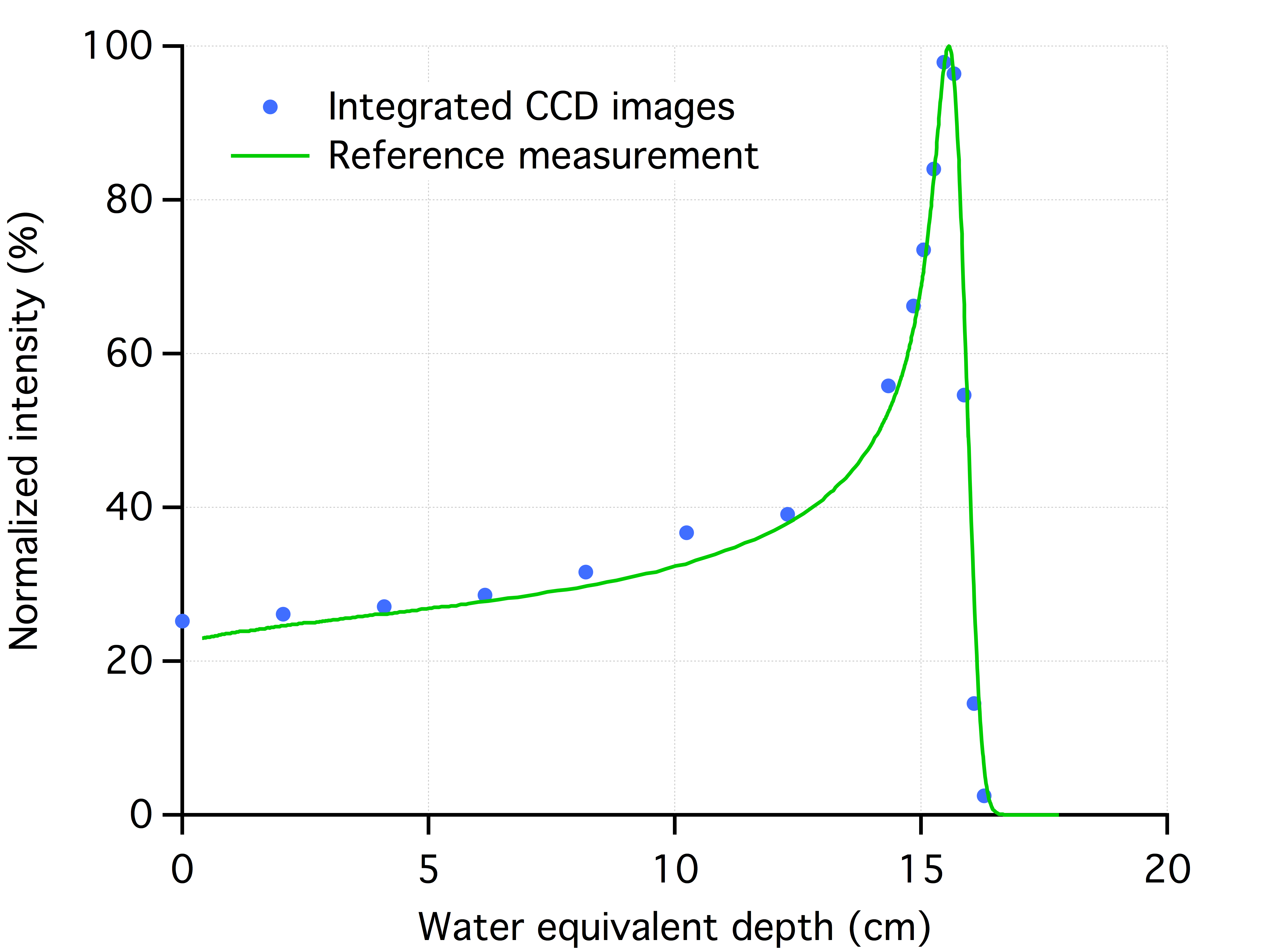}}
\caption{Depth--dose curve comparing the deposited charge with the integrated image intensity as a function of water-equivalent depth.}
\label{fig:ccdCurveFull}
\end{figure}

The capability to reconstruct deposited dose was used to record a depth--dose curve as shown in figure \ref{fig:ccdCurveFull}. Blocks of ``solid water'', i.e. material with a density equivalent to water, were added between the beam exit window and the detector prototype to record the deposited dose at different water-equivalent depths. The recorded values showed the characteristic Bragg peak and allowed the ratio of the peak dose to the dose at zero water-equivalent depth to be reconstructed accurately.

The following section presents beam profiles and particle counts recorded with the optically read out prototype in high-energy muon and pion beams.

\section{Muon and pion beam profiling}
\label{sec:muonPionBeam}

\subsection{Event-by-event beam profile reconstruction}
\label{sec:event-by-event}

These measurements exploited the high frame rate of the Phantom S710 CMOS camera, on the order of \SI{1000}{\hertz}. Such a frame rate makes it possible to resolve individual ionisation events and study them in detail, enabling an event-by-event reconstruction approach that differs from the traditional integrated imaging technique. This is because the exposure time is short enough to avoid pile-up, ensuring that individual ionisation clusters remain separated and do not overlap within the same pixel region of the GEM active area.

\begin{figure}[h!]
  \centering
  \begin{minipage}{0.35\textwidth}
    \centering
    \includegraphics[width=\linewidth]{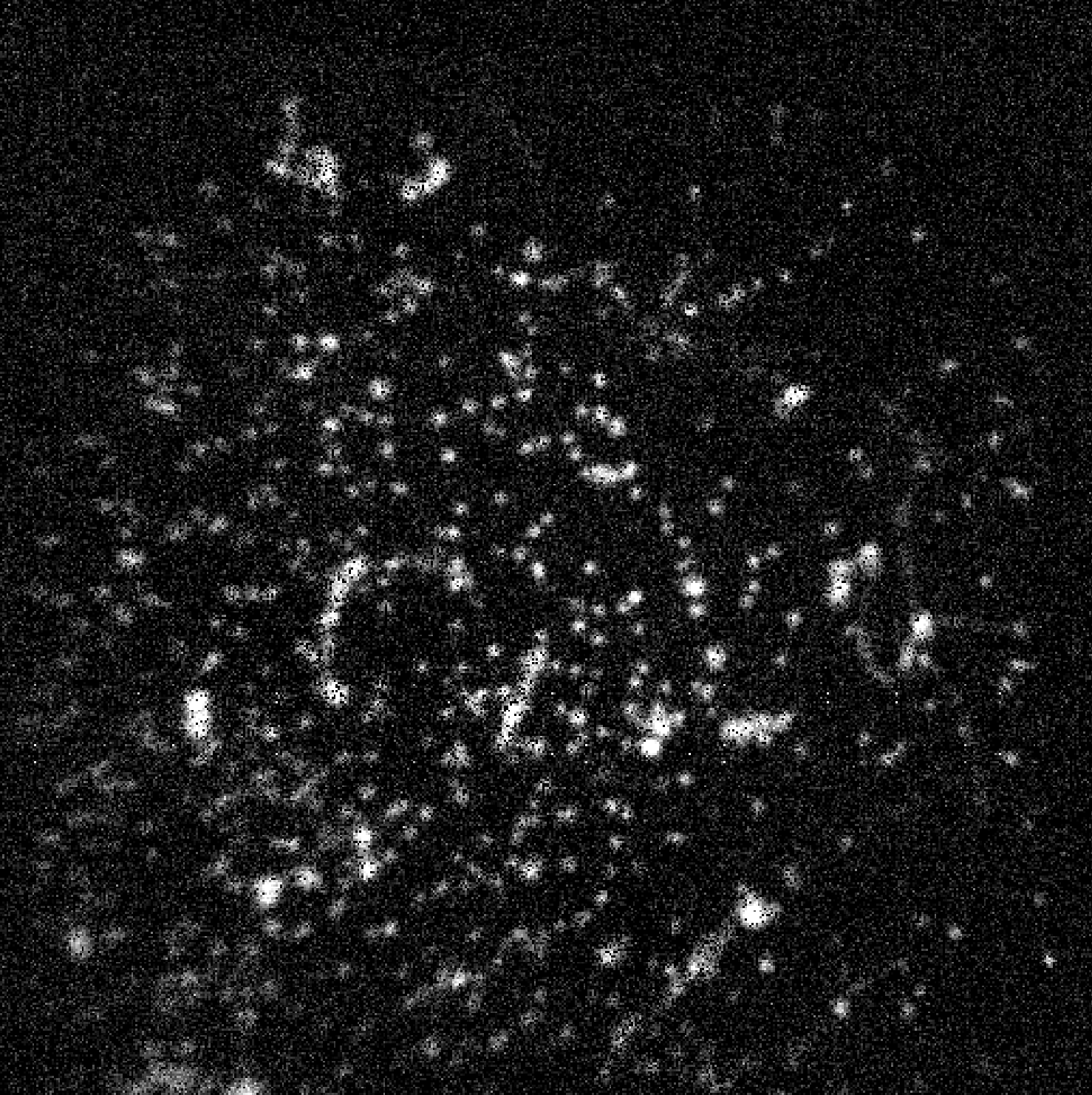}
  \end{minipage}
  \hspace{0.08cm}
  \begin{minipage}
  {0.35\textwidth}
    \centering
    \includegraphics[width=\linewidth]{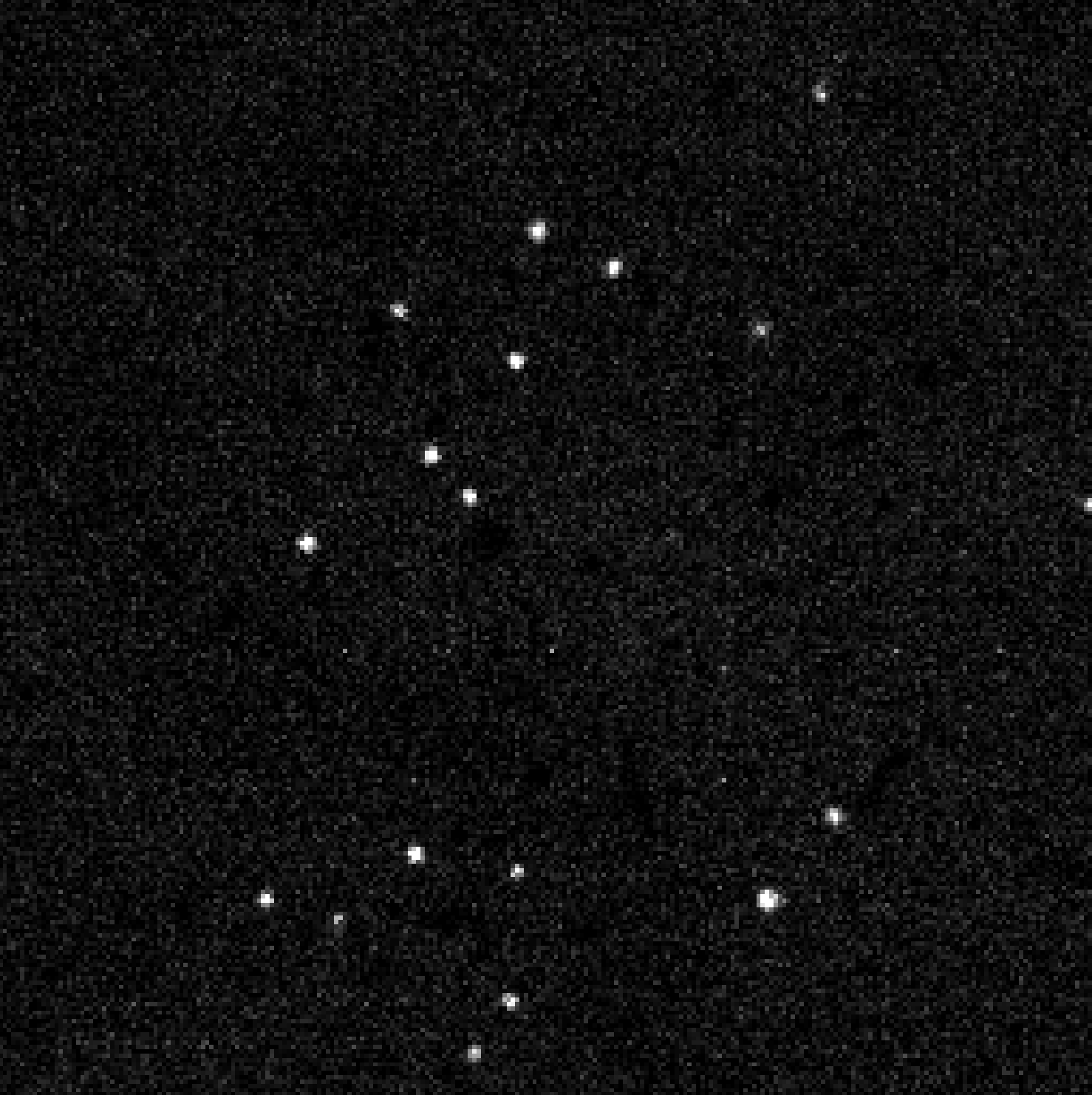}
  \end{minipage}
  \caption{Frames of muon beam spills of comparable rate acquired at \SI{30}{\hertz} (\textbf{left}) and \SI{500}{\hertz} (\textbf{right}) with the Phantom S710 camera. The frame rate of \SI{30}{\hertz} is close to the upper limit of the Retiga R6. The higher rate of the S710 enables event-by-event imaging.  }
  \label{fig:muons_diff_hz}
\end{figure}

A dedicated software pipeline was developed to process single camera frames, identify clusters, and extract their properties, such as area, total intensity, and centre-of-mass coordinates in both the $x$ and $y$ dimensions of the \SI{10}{\centi\metre} \(\times\) \SI{10}{\centi\metre} GEM active area. The detection algorithm is outlined below and described in more detail in \cite{}.

A frame acquired by the imaging sensor can be represented as a two-dimensional matrix of pixels, where each pixel value corresponds to the amount of light recorded during the defined camera exposure time. An ionisation event, such as one produced by an $^{55}$Fe X-ray or a charged particle from a beam traversing the chamber head-on, typically appears as a localised cluster of high pixel intensities. The cross section of the cluster intensity exhibits a Gaussian-like shape, stemming from the diffusion of primary electrons in the drift gap and their subsequent multiplication in the GEM amplification stages.

Background is suppressed in three steps. First, a set of dark frames is averaged pixel by pixel to create a reference background, which is subtracted from each acquired frame. This removes persistent hot-pixel contributions and brings the sensor baseline closer to zero. As a second step, a threshold pixel intensity value is applied: all pixels with intensities below this threshold are set to zero, leaving only significant ionisation clusters corresponding to real events.
Subsequently, a nearest-neighbour clustering algorithm identifies connected components in each frame and extracts their area, total intensity and centroid coordinates \(x\) and \(y\). Finally, only clusters within a specified range of areas are retained. The maximum size cut helps to reject unwanted events, such as discharges or cosmic muon tracks, which would otherwise bias the analysis, whereas the minimum size cut further reduces above-average noise contributions, which can be mistaken for an ionisation cluster.

Moreover, each cluster is tagged with its frame number and assigned a cluster index within that frame. This enables the study of the temporal evolution of the beam spill by counting the clusters detected per frame and converting the frame index to time using the acquisition timing.

The algorithm described above was initially tested in the laboratory using an $^{55}$Fe X-ray source, demonstrating reliable cluster detection efficiency and a linear response between the deposited energy and the reconstructed cluster intensity.

The following figures in this section present selected results from the July 2025 DRD1 test-beam campaign, focusing on event-by-event muon and pion beam spill reconstruction and its comparison with integrated imaging. To test whether beam monitoring using the event-by-event approach is feasible with the developed software, the reconstructed spill profiles and total cluster counts per spill were compared with reference data. The reference counts per spill came from two upstream scintillators with the same active area as the GEM, operated in coincidence. The beam shape was cross-checked using other detectors in the beamline, such as the DRD1 Beam Telescope \cite{Scharenberg2023}. The event-by-event approach provides a direct particle count per spill that can be compared with the reference to assess the reconstructed beam rate.

\begin{figure}[h!]
    \centering
    \includegraphics[width=0.87\linewidth]{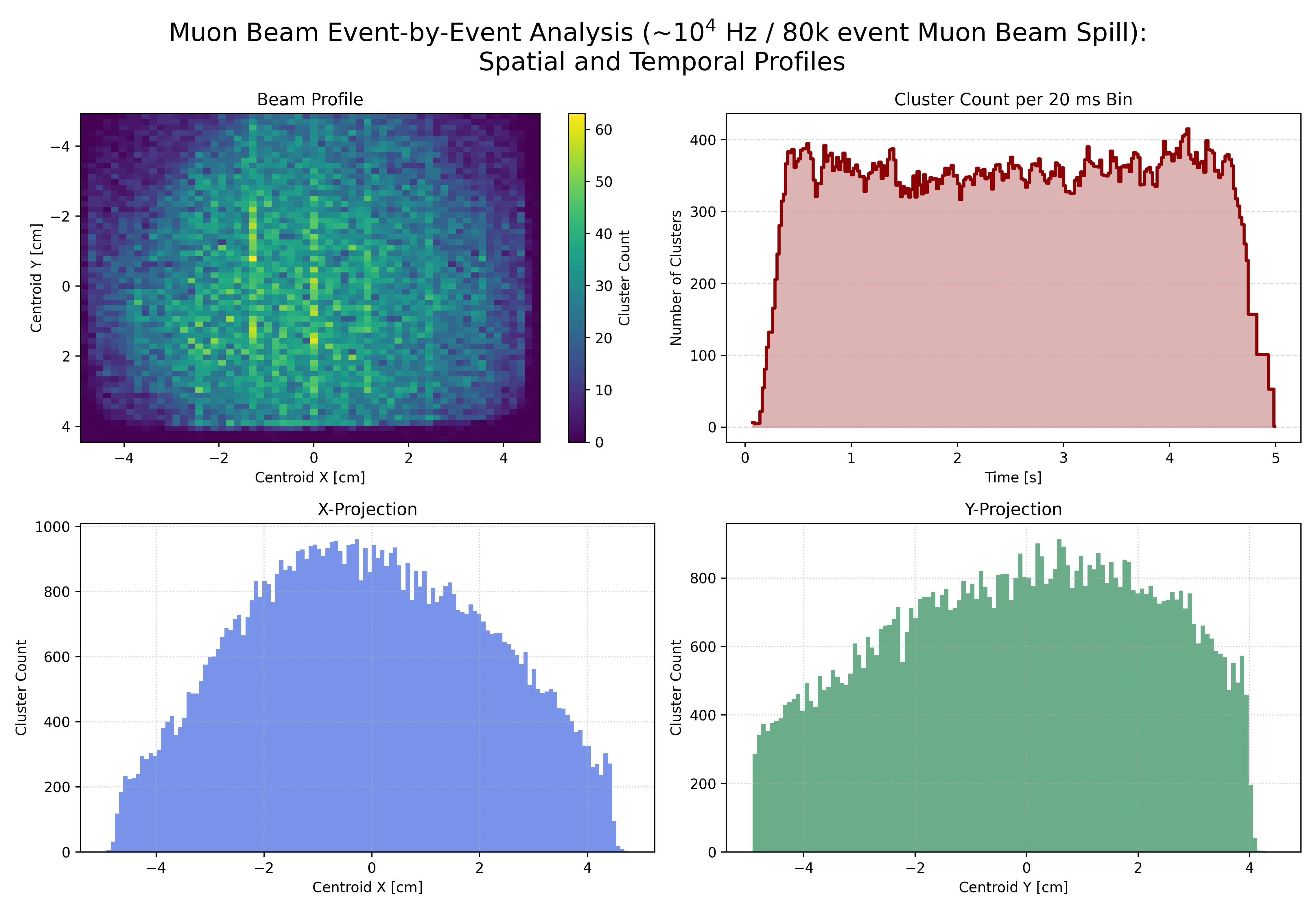}
    \caption{Reconstruction of one \SI[per-mode=symbol]{150}{\giga\electronvolt\per\momentumc} muon beam spill using the event-by-event technique at an acquisition frame rate of \SI{500}{\hertz}, with an exposure time of \SI{2}{\milli\second}. The beam profile is depicted as a 2D histogram of the \(x\) and \(y\) coordinates of the detected ionisation cluster centroids. The bin width in the time histogram is \SI{20}{\milli\second}, corresponding to \num{10} frames of \SI{2}{\milli\second} each.
    In total, \num{80000} clusters were counted, which was near the reference value of \num{100000} provided by the aforementioned upstream scintillators in coincidence mode.}
    \label{fig:muon_beam_results}
\end{figure}

\begin{figure}[h!]
    \centering
    \includegraphics[width=0.8\linewidth]{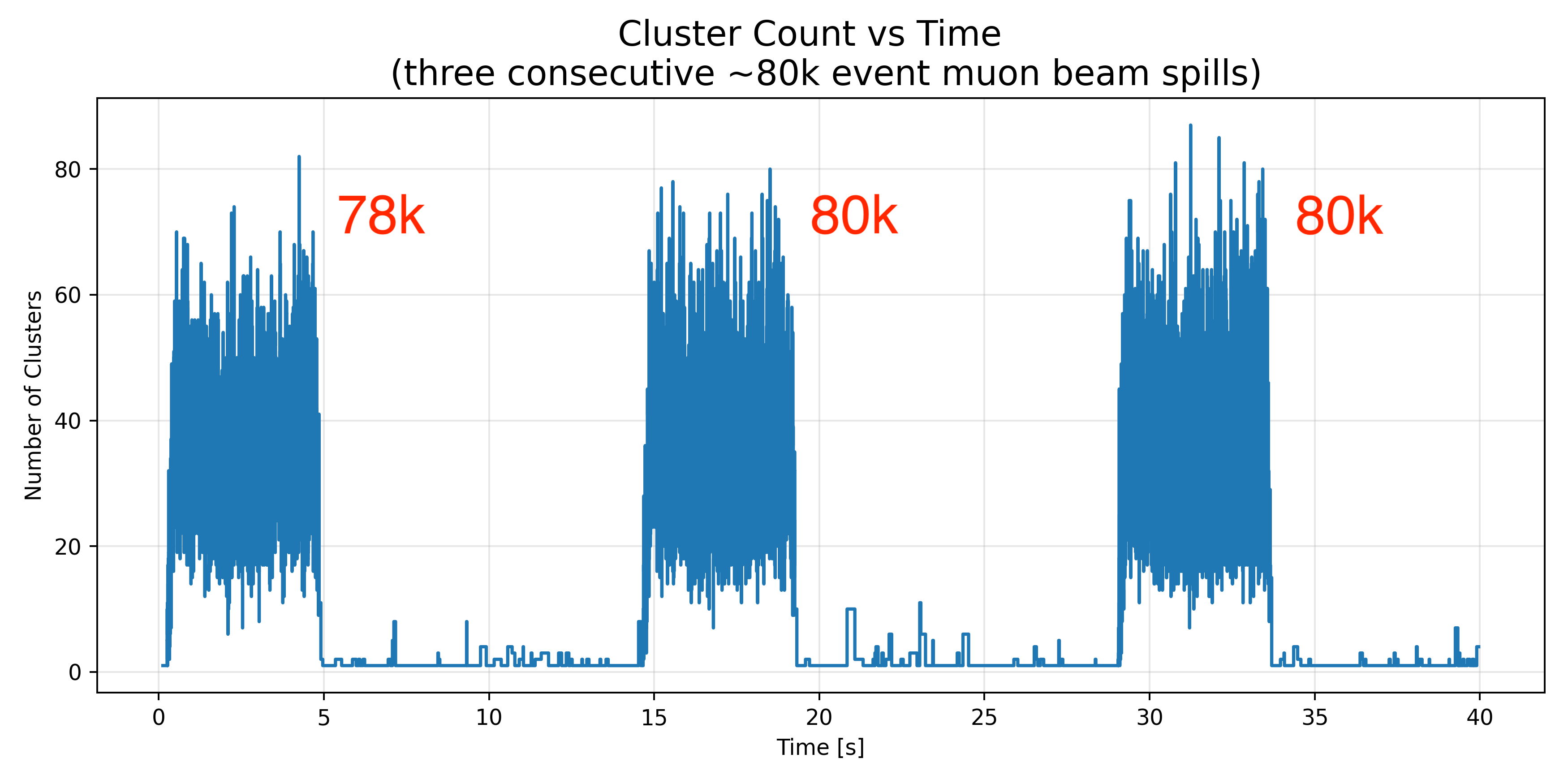}
    \caption{Temporal evolution (cluster count vs. time) of three consecutive muon beam spills of the same rate, reconstructed using the event-by-event technique. Each of the intervals of \SI{5}{\second} with high cluster counts corresponds to one beam spill. The number of detected clusters per spill (annotated in red) is consistent across spills, demonstrating the robustness of the cluster-detection algorithm. Further analysis can be found in \cite{lazek_2025_t2454-wbv85}. }
    \label{fig:placeholder}
\end{figure}

\begin{figure}[h!]
    \centering

    \begin{minipage}{0.85\linewidth}
        \centering
        \includegraphics[width=\linewidth]{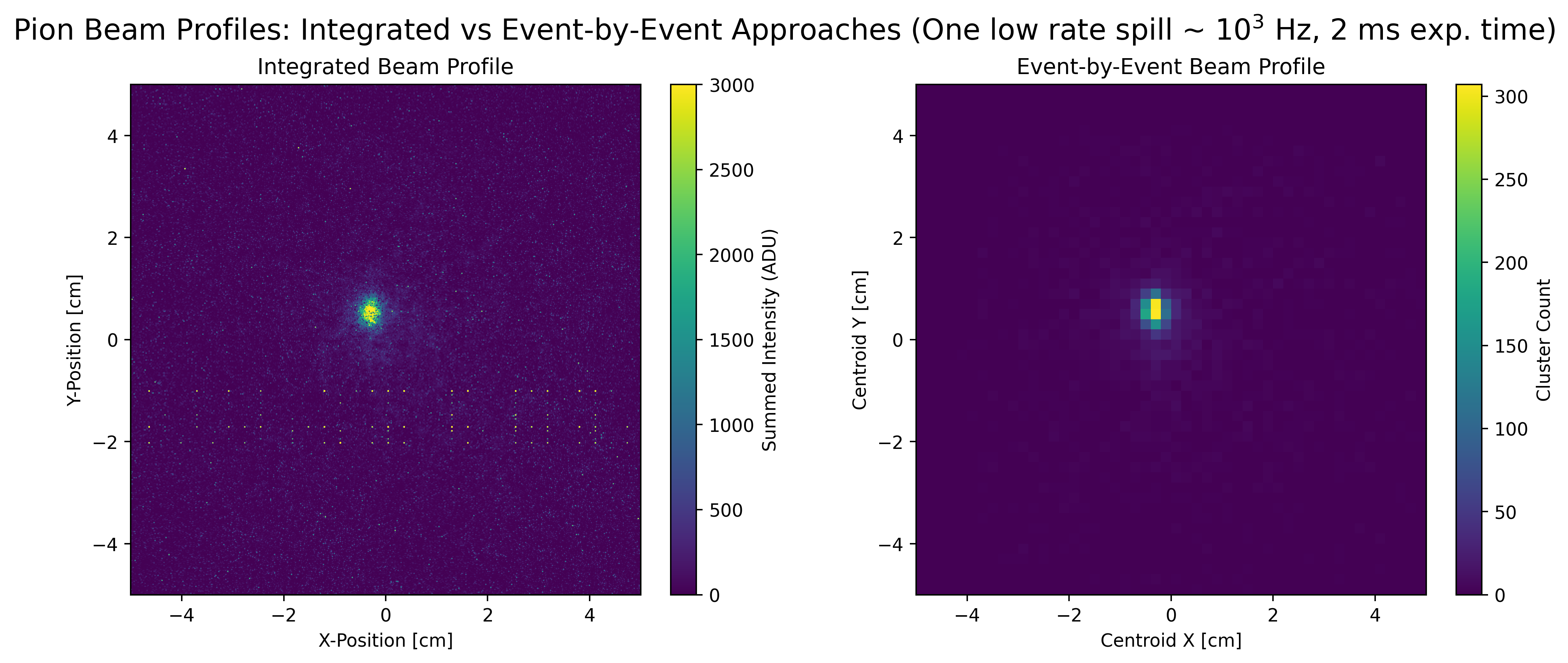}
    \end{minipage}

    \vspace{0.1cm}

    \begin{minipage}{0.85\linewidth}
        \centering
        \includegraphics[width=\linewidth]{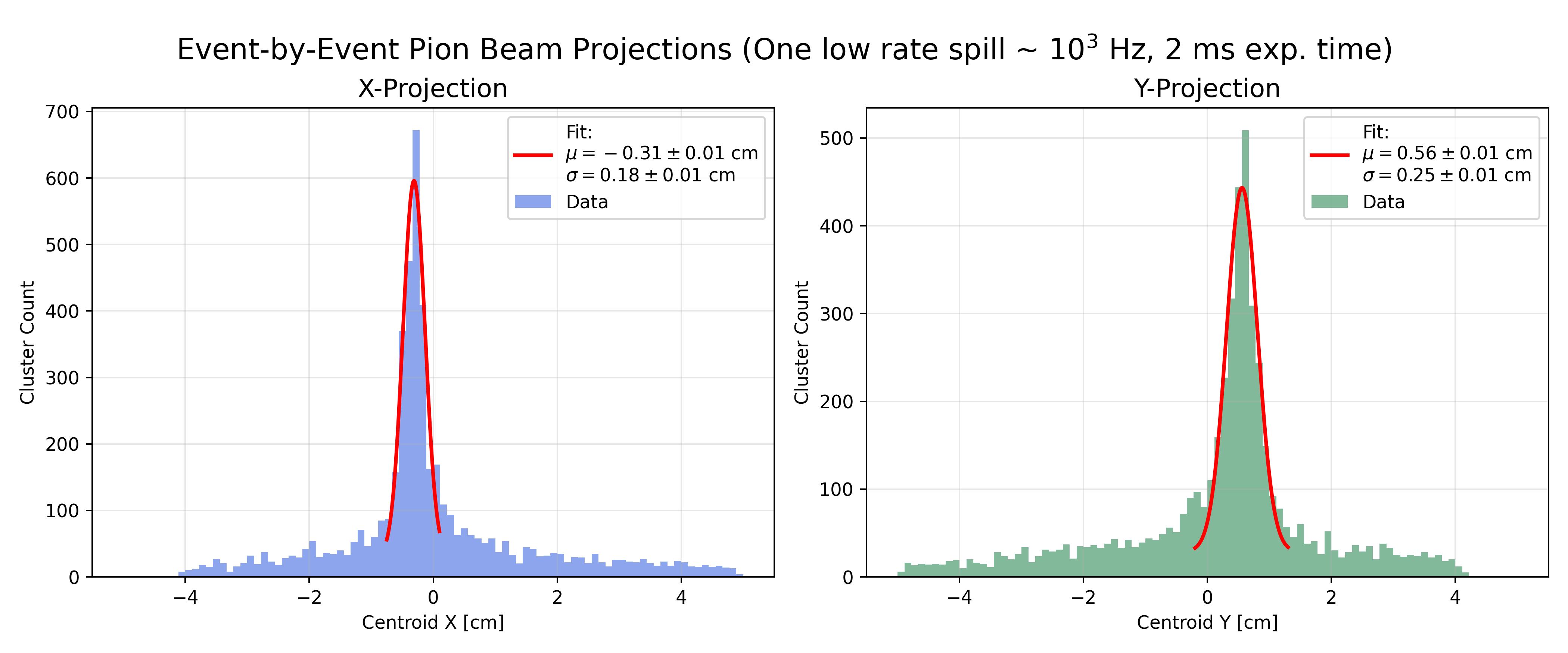}
    \end{minipage}

    \vspace{0.1cm}

    \begin{minipage}{0.85\linewidth}
        \centering
        \includegraphics[width=\linewidth]{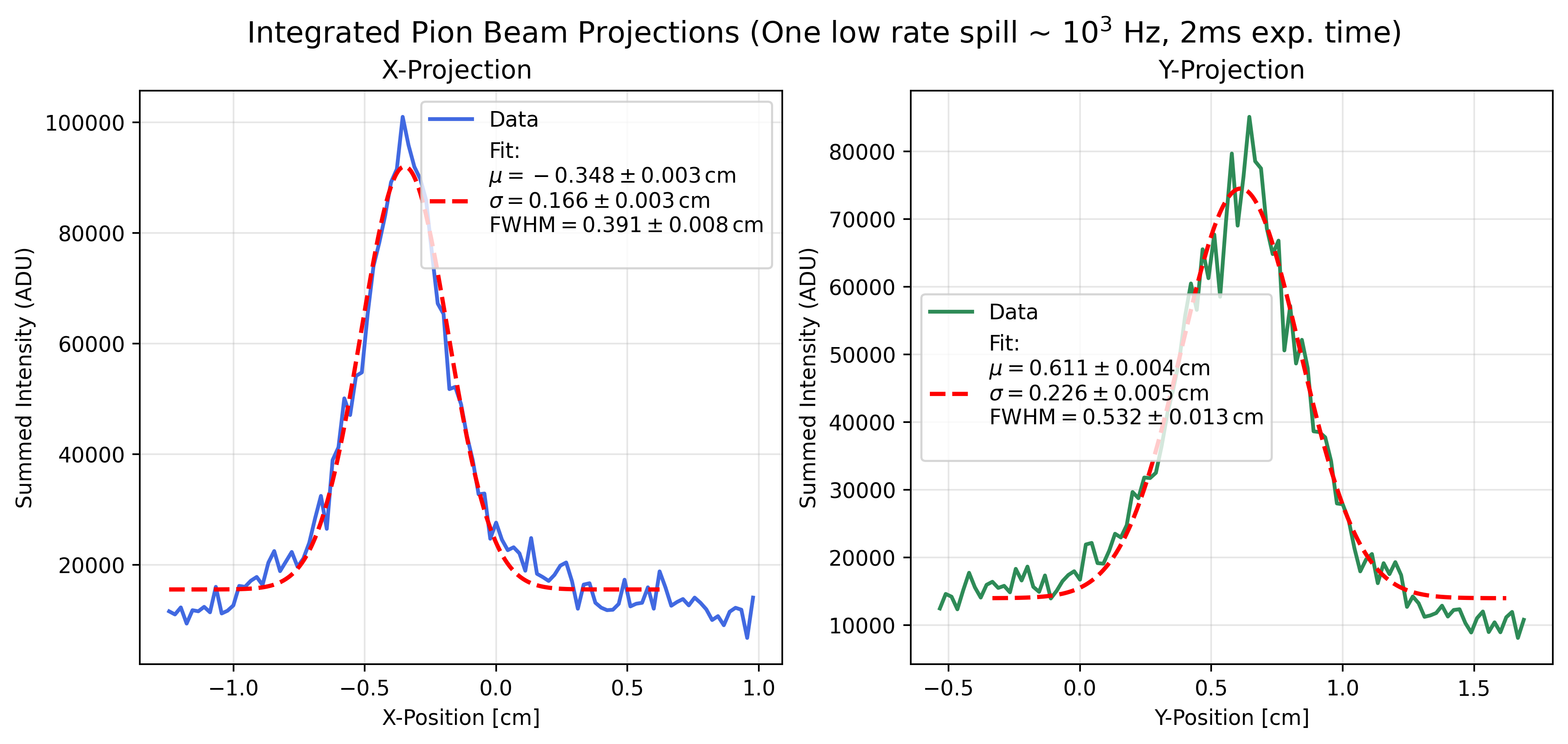}
    \end{minipage}

    \caption{Comparison of a \SI[per-mode=symbol]{150}{\giga\electronvolt\per\momentumc} pion beam spill profile acquired using both the event-by-event and integrated approaches simultaneously. \textbf{Top:} For the integrated approach, the background was subtracted from each frame and a pixel threshold was applied. Cluster areas were filtered only in the event-by-event approach. Hot pixels appeared during the spill and persisted after subtraction of the average dark frame. Cluster-size filtering in the event-by-event approach rejected these contributions. \textbf{Middle:} Both projections show clear Gaussian distributions corresponding to the main pion beam, with additional contributions in the tails that can be attributed to the beam halo, since the background is already suppressed by the cluster detection algorithm. Moreover, the sharp drop-off at \(\pm\SI{4.5}{\centi\metre}\) corresponds to the limits of the GEM active area. \textbf{Bottom:} The peak positions and widths show good agreement with the event-by-event profiles, demonstrating consistency between both approaches. Overall, the cluster detection algorithm showed good efficiency in cluster counting, with \num{5000} events detected compared with \num{5500} recorded by the upstream reference scintillators, yielding an efficiency of \SI{90}{\percent}. }
    \label{fig:pion_event_vs_integrated}
\end{figure}

\clearpage

\begin{figure}[h!]
    \centering
    \includegraphics[width=0.85\linewidth]{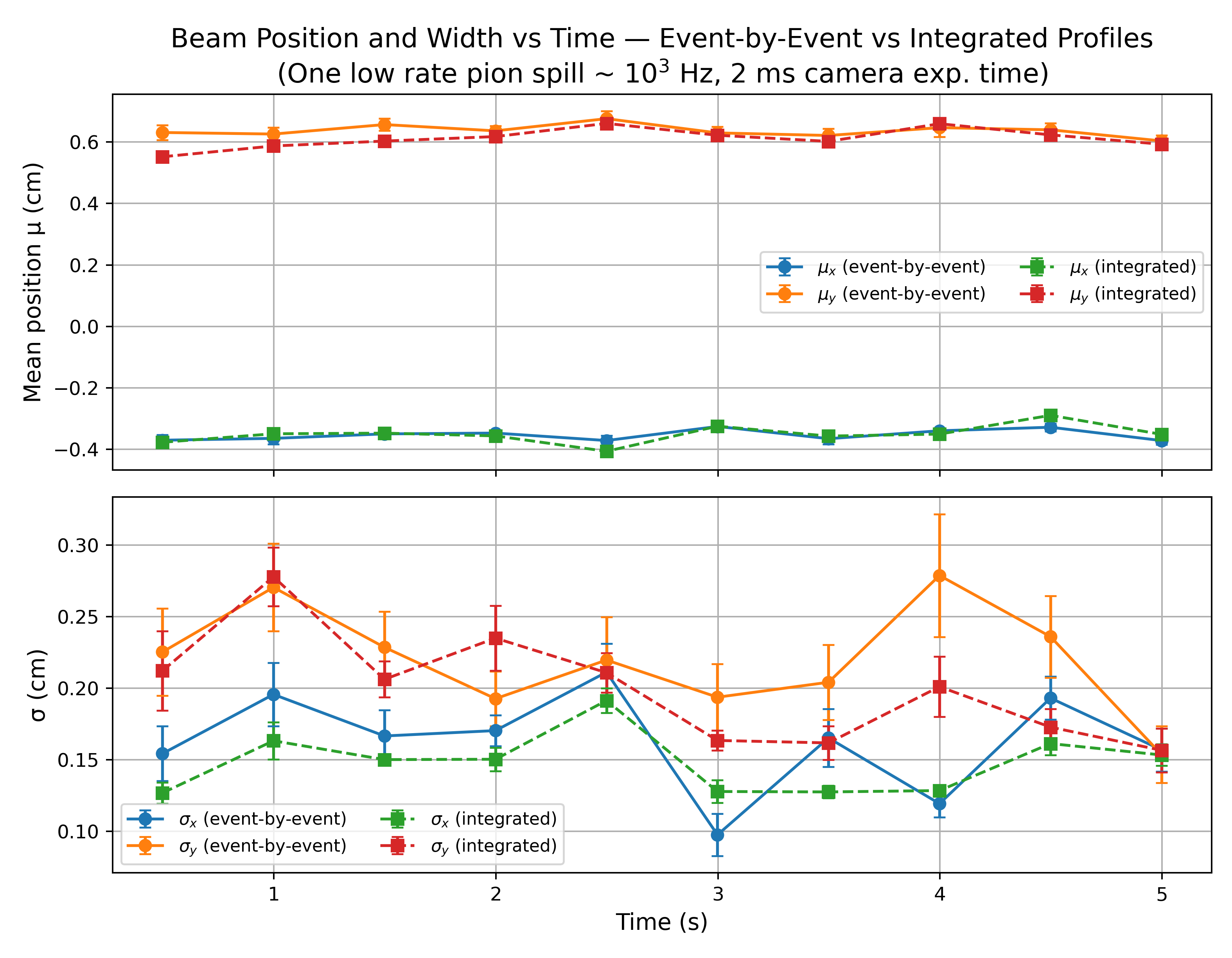}
    \caption{Temporal evolution of the pion beam spill profile from figure \ref{fig:pion_event_vs_integrated}, divided into independent intervals of \SI{0.5}{\second}. The fitted peak parameters (mean $\mu$ and width $\sigma$) are compared for the integrated and event-by-event approaches. The mean peak position values are well aligned and follow a similar trend, while the widths also show good agreement with a few outliers present.}
    \label{fig:integrated_vs_event_time_evol}
\end{figure}

\subsection{Beam divergence and deflection in the GOLIATH magnet}
\label{sec:deflectionMeasurement}

\begin{figure}[h!]
    \centering

    \begin{minipage}{0.37\textwidth}
        \centering
        \includegraphics[width=\linewidth]{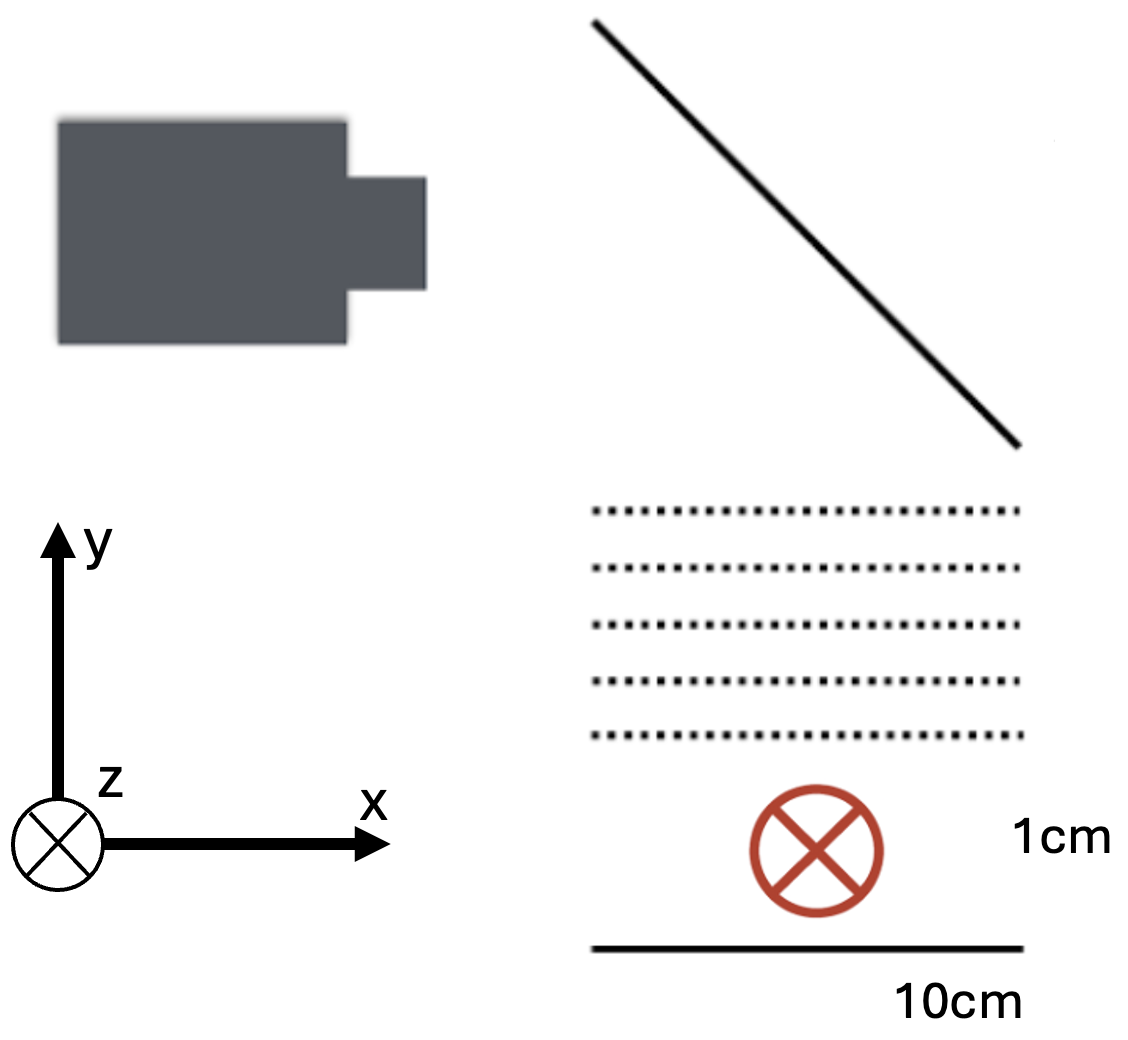}
    \end{minipage}
    \hspace{.04\textwidth}
    \begin{minipage}{0.32\textwidth}
        \centering
        \includegraphics[width=\linewidth]{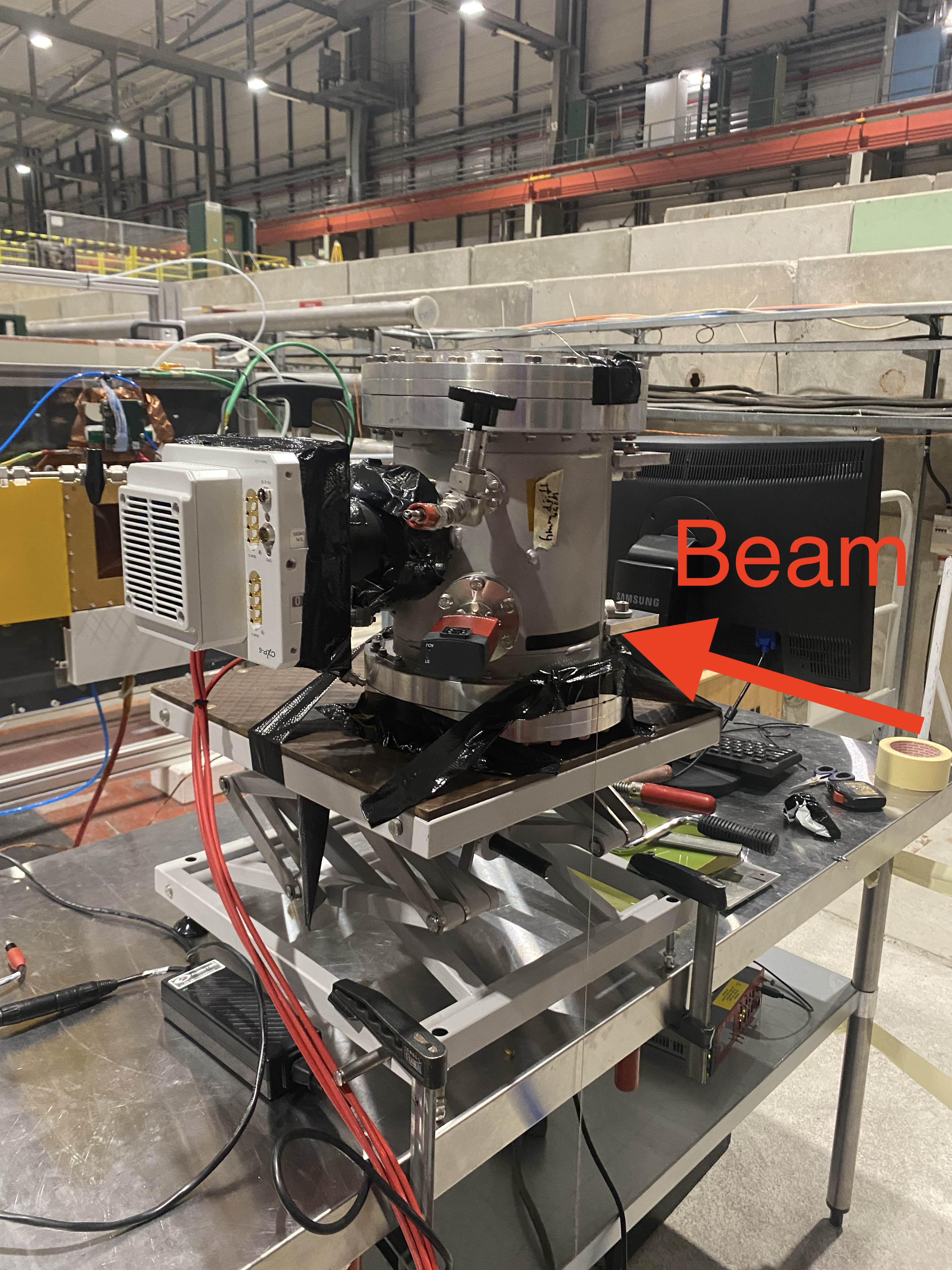}
    \end{minipage}

    \vspace{1em}

    \begin{minipage}{0.37\textwidth}
        \centering
        \includegraphics[width=\linewidth]{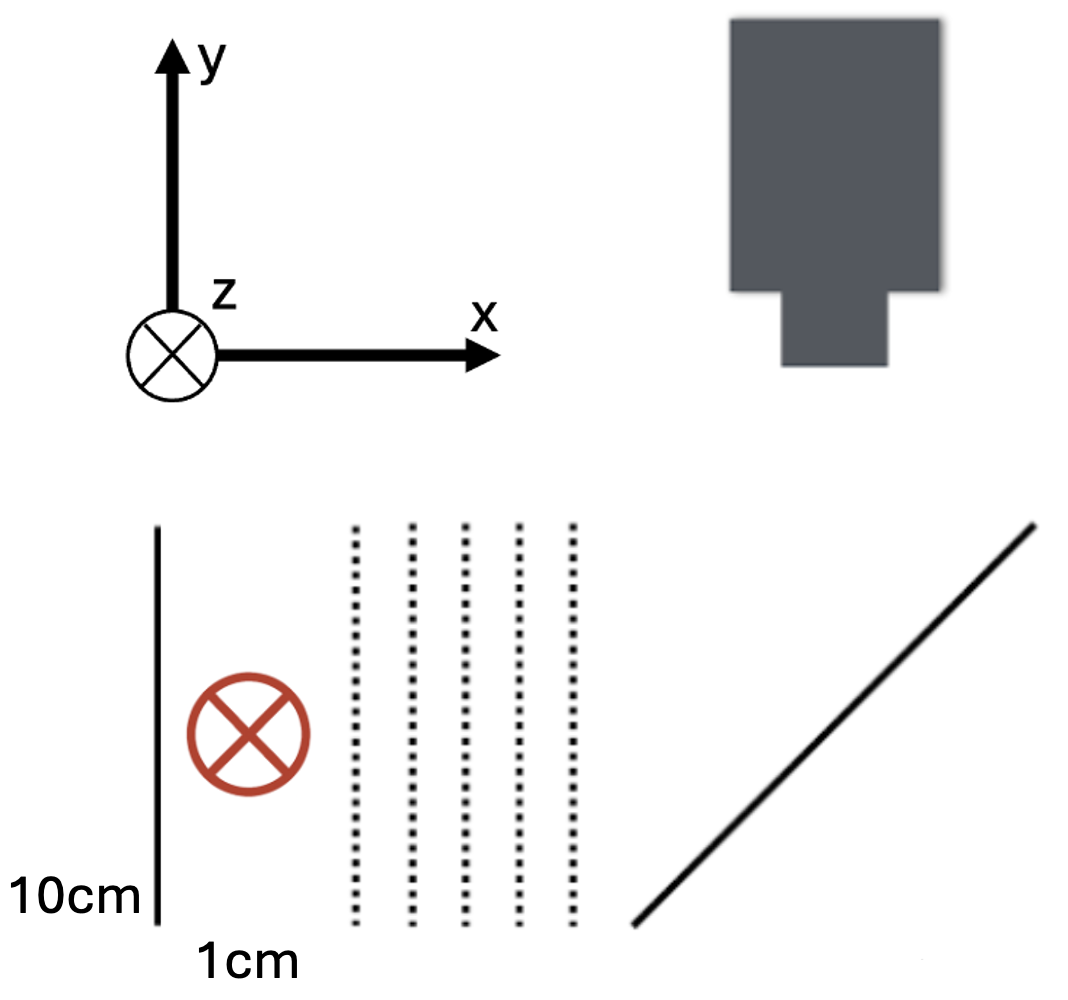}
    \end{minipage}
    \hspace{.04\textwidth}
    \begin{minipage}{0.32\textwidth}
        \centering
        \includegraphics[width=\linewidth]{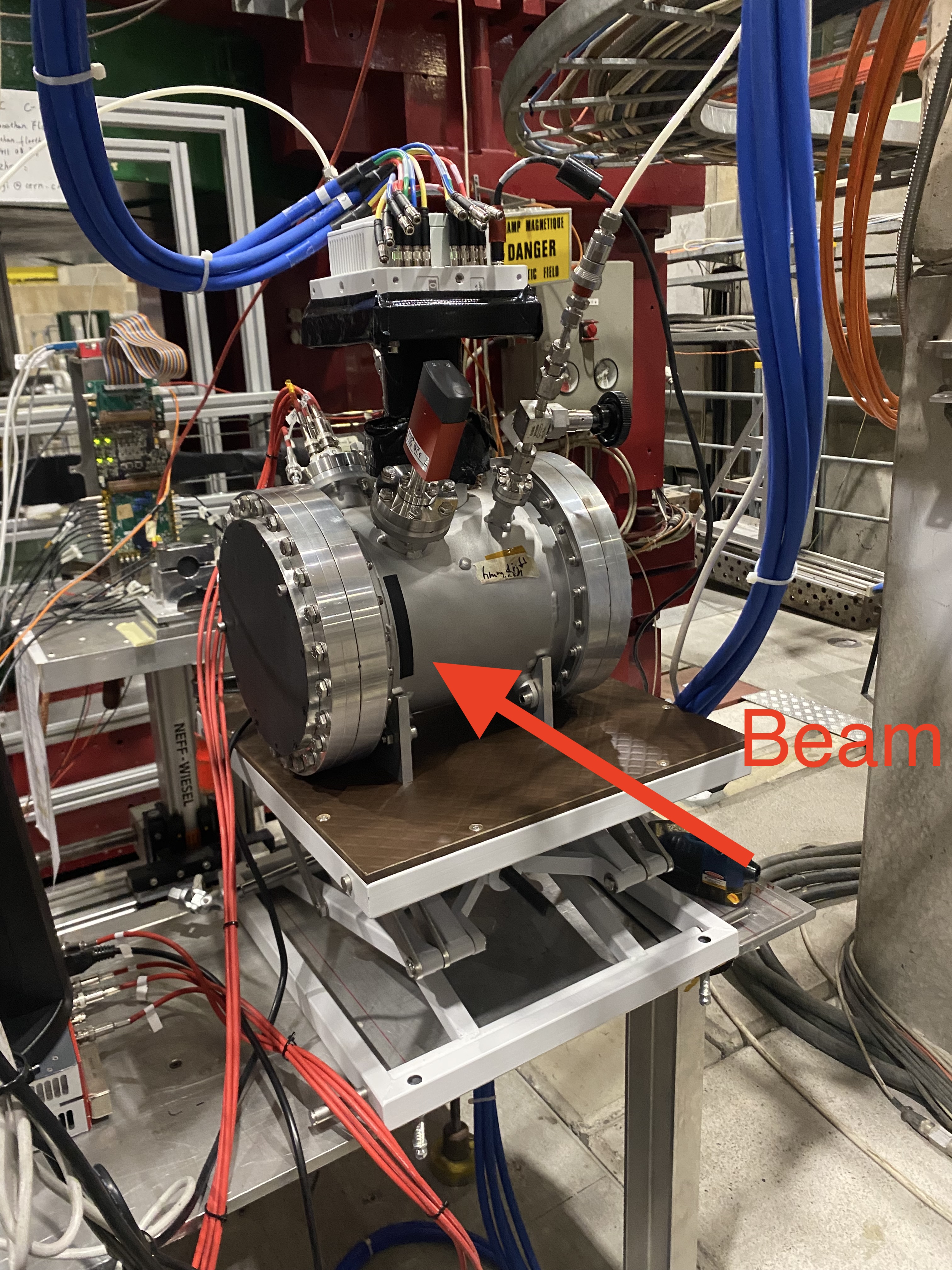}
    \end{minipage}

    \caption{Schematic and corresponding test-beam setups for measuring the beam divergence (schematics not to scale). The setups record particle track projections in the \(x\)--\(z\) plane (\textbf{top}) and the \(y\)--\(z\) plane (\textbf{bottom}). The red crosses indicate that the beam travels into the page. }
    \label{fig:track_projections}
\end{figure}

\begin{figure}[h!]
  \centering

  \begin{minipage}{0.35\textwidth}
    \centering
    \includegraphics[width=\linewidth]{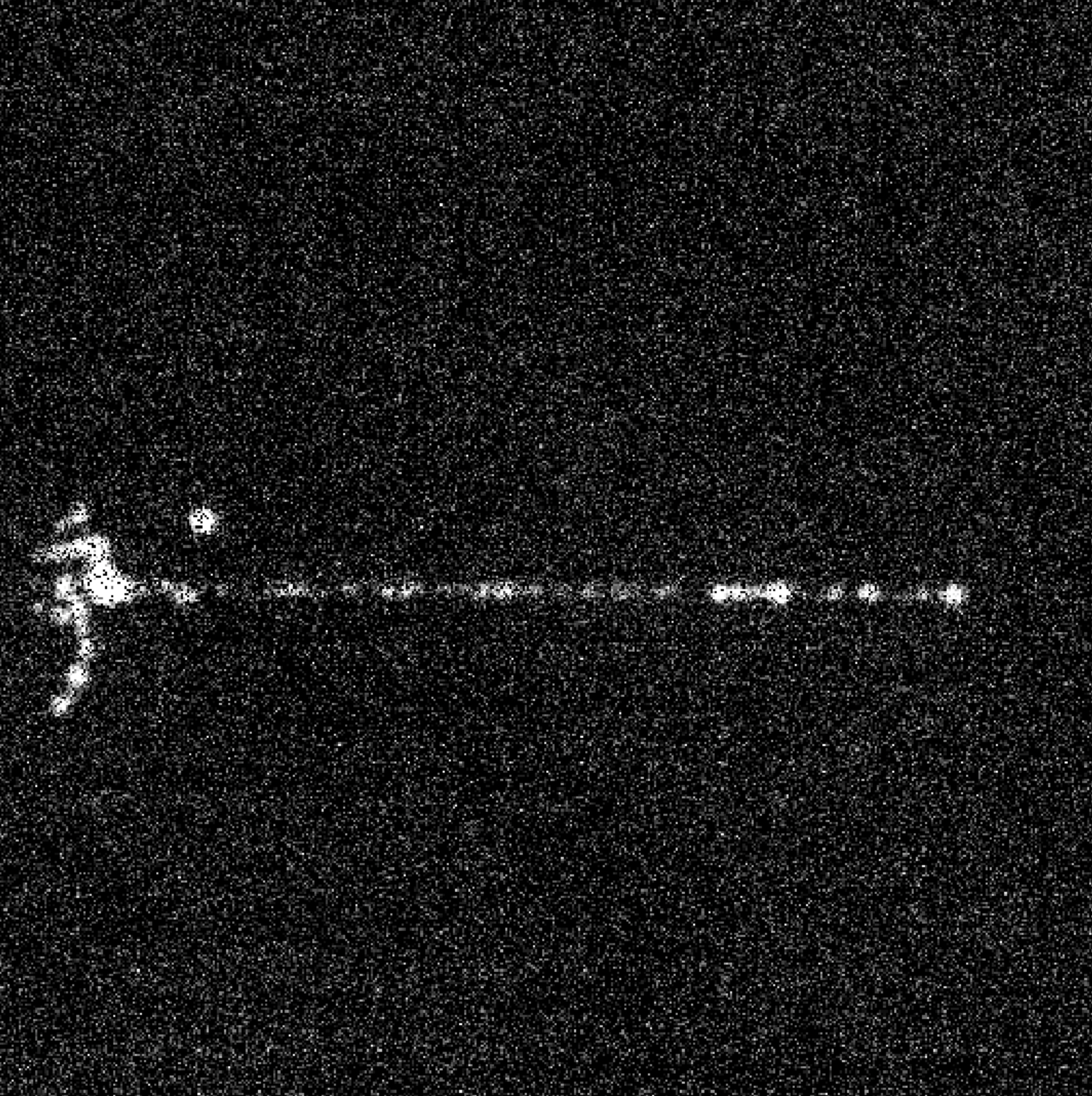}
  \end{minipage}
  \hspace{0.08cm}

  \begin{minipage}
  {0.35\textwidth}
    \centering
    \includegraphics[width=\linewidth]{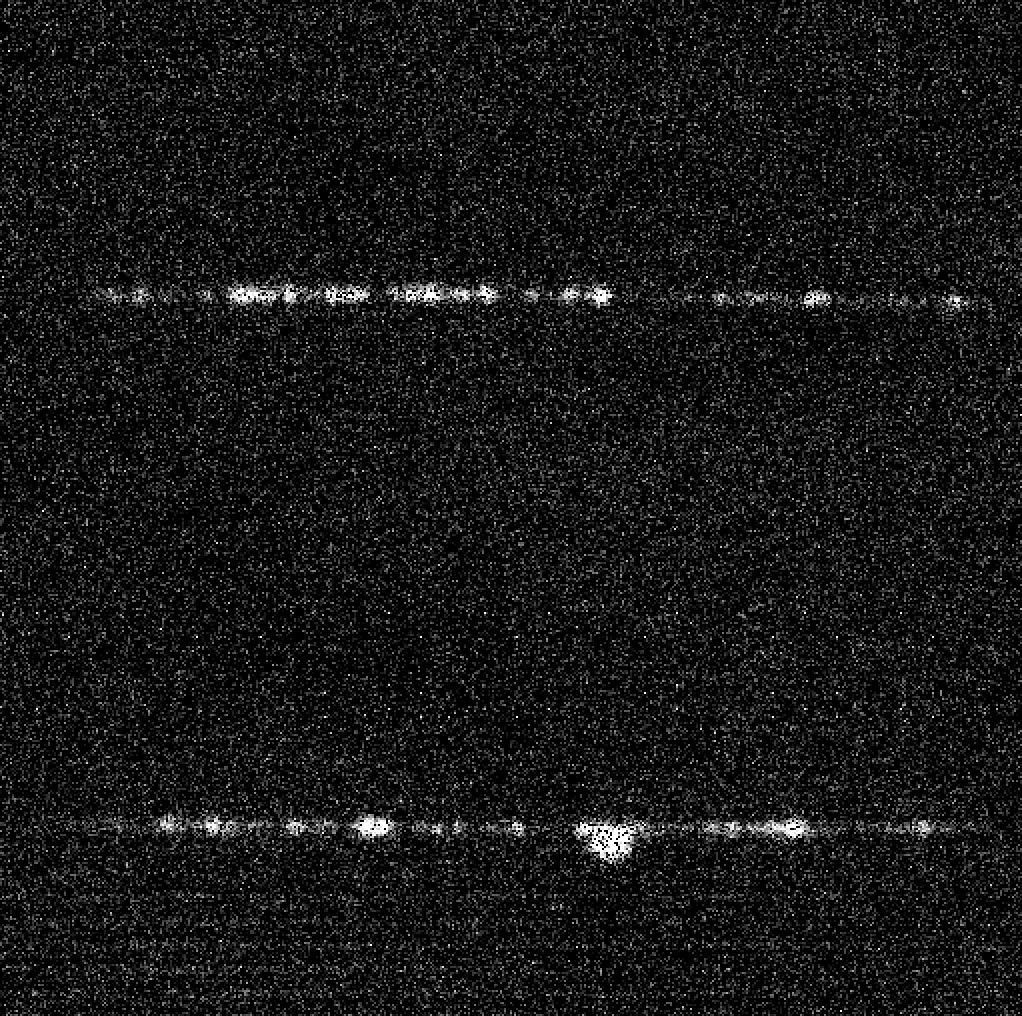}
  \end{minipage}

  \caption{Example muon track projections acquired using the above setups. Particles are entering on the left (upstream) and leaving on the right (downstream).}
  \label{fig:muon_tracks}
\end{figure}

The experimental setup, as shown in figure \ref{fig:setup}, can be placed head-on in the beam, with the cathode and GEM foils oriented perpendicular to the beam. This allows for particle counting through characterisation of the circular ionisation spots created by particles passing straight through.  Alternatively, the detector can be rotated by \ang{90} horizontally or vertically so that the cathode and GEM foils are parallel to the beam, as depicted in figure \ref{fig:track_projections}. In this configuration, the detector records particle tracks rather than circular spots. In particular, such detector orientations provide access to \(x\)--\(z\) and \(y\)--\(z\) projections of the tracks, resulting in frames as shown in figure \ref{fig:muon_tracks}. By fitting straight lines to the projected tracks, angular distributions of the particles in both planes are obtained, from which the beam divergence is determined.

The Hough transform was used to fit straight lines to the particle tracks. It parametrises a line in two dimensions by the perpendicular distance from the origin to the line and the angle that this perpendicular makes with the \(x\)-axis. The track angles returned by the reconstruction software were used to determine the beam divergence.

\clearpage

In order to suppress background contributions, a dark-field subtraction was first applied, followed by a pixel value threshold cut to ``skeletonise'' the tracks. Each track exhibits a Gaussian-like ionisation profile perpendicular to its axis. The threshold restricts the fit to the high-intensity region around the track centre, narrowing the apparent track and improving the angular fit. The procedure uses a slightly higher pixel threshold than the particle-counting analysis.
\begin{figure}[h!]
    \centering
    \includegraphics[width=0.99\linewidth]{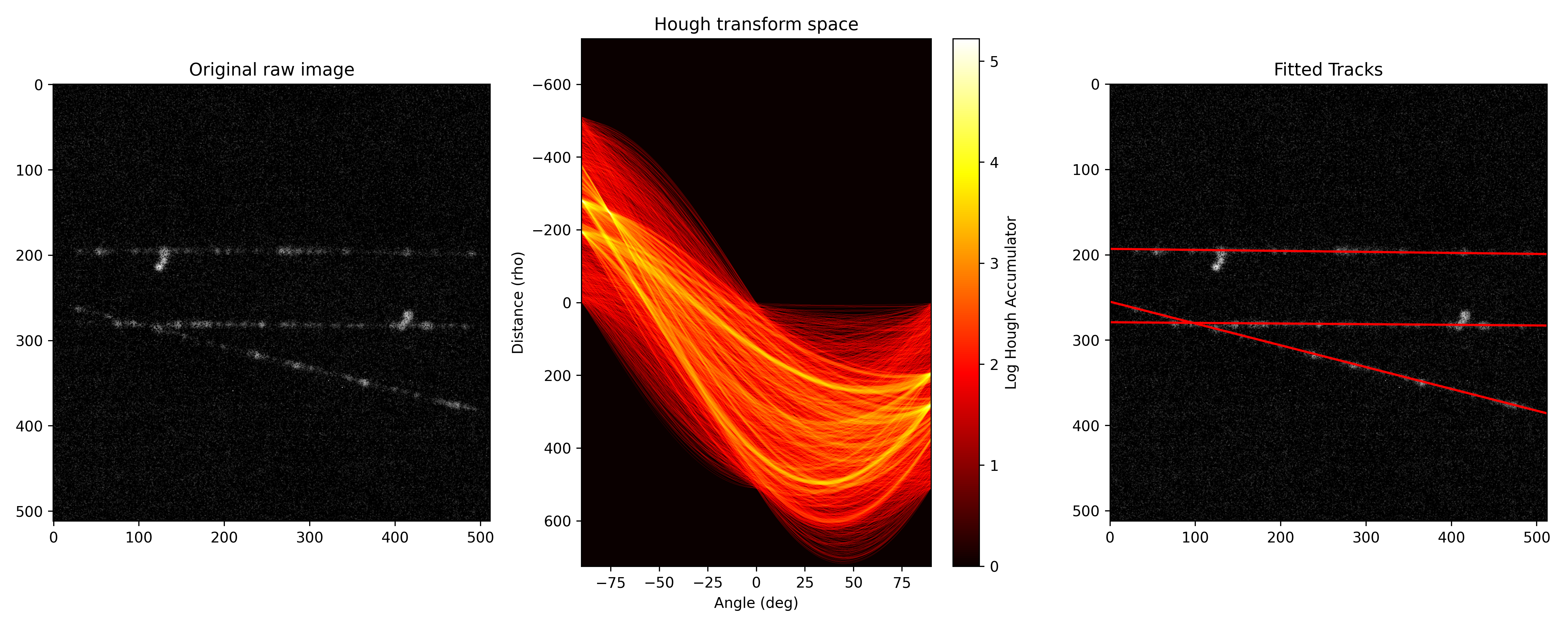}
    \caption{Example Hough transform procedure. \textbf{Left:} Raw frame acquired after background subtraction. \textbf{Middle:} Corresponding Hough space, where each point corresponds to a different fitted line and the intensities to the goodness of the fit. \textbf{Right:} Frame with the fitted tracks overlaid. }
    \label{fig:hough_example}
\end{figure}

\begin{figure}[h!]
    \centering

    \begin{minipage}{0.45\textwidth}
        \centering
        \includegraphics[width=\linewidth]{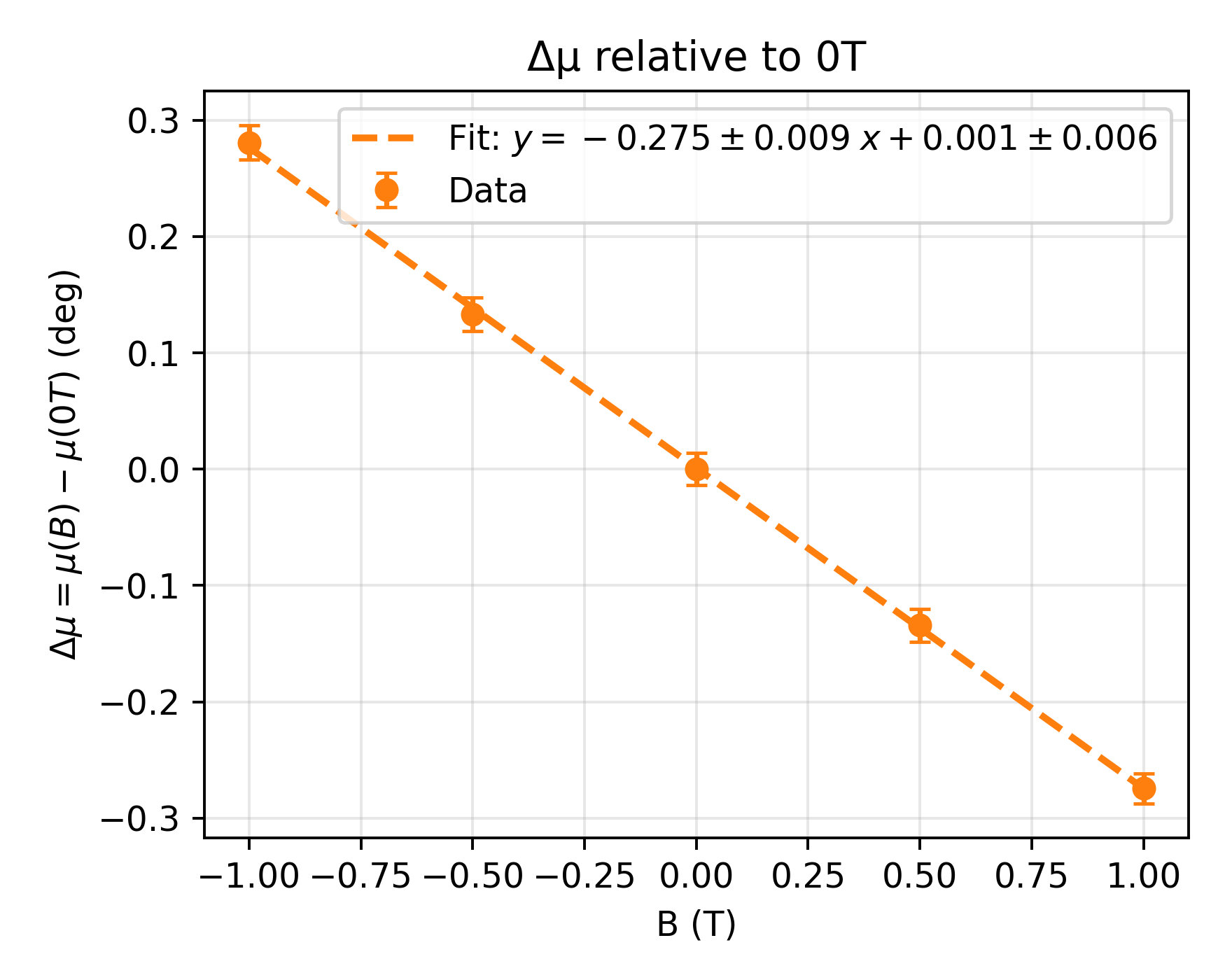}
    \end{minipage}%
    \hspace{.06\textwidth}
    \begin{minipage}{0.4\textwidth}
        \centering
        \begin{tabular}{c c}
            \hline
            Magnetic field $B$ [\si{\tesla}] & $|\Delta\mu|$ [\si{\degree}] \\
            \hline
            $\num{-1.0} \to \num{-0.5}$ & \num{0.1476(154)} \\
            $\num{-0.5} \to \num{0.0}$ & \num{0.1332(144)} \\
            $\num{0.0} \to \num[retain-explicit-plus=true]{+0.5}$ & \num{0.1343(140)} \\
            $\num[retain-explicit-plus=true]{+0.5} \to \num[retain-explicit-plus=true]{+1.0}$ & \num{0.1402(133)} \\
            \hline
        \end{tabular}
    \end{minipage}
    \caption{Change of the reconstructed beam angle $\Delta\mu$ relative to the mean value at \(B = \SI{0}{\tesla}\) as a function of the applied magnetic field. \textbf{Left:} Linear fit to the measured angle shifts, demonstrating the expected proportionality between beam deflection and magnetic field strength. \textbf{Right:} Extracted numerical values of $|\Delta\mu|$ for different magnetic field intervals. The results are in good agreement with values calculated from \cite{Rosenthal:2310483}.}
    \label{fig:delta_mu_results}
\end{figure}

The Hough transform analysis was used to measure the angular deflection of muons passing through the GOLIATH magnet \cite{Rosenthal:2310483}. Tracks at various magnetic field strengths were recorded and fitted, yielding mean angle distributions. The results and their comparison with theory are presented in figures \ref{fig:divergence_magnet_scan} and \ref{fig:delta_mu_results}.

\begin{figure}[h!]
  \centering
  \begin{minipage}{0.4\textwidth}
    \centering
    \includegraphics[width=\linewidth]{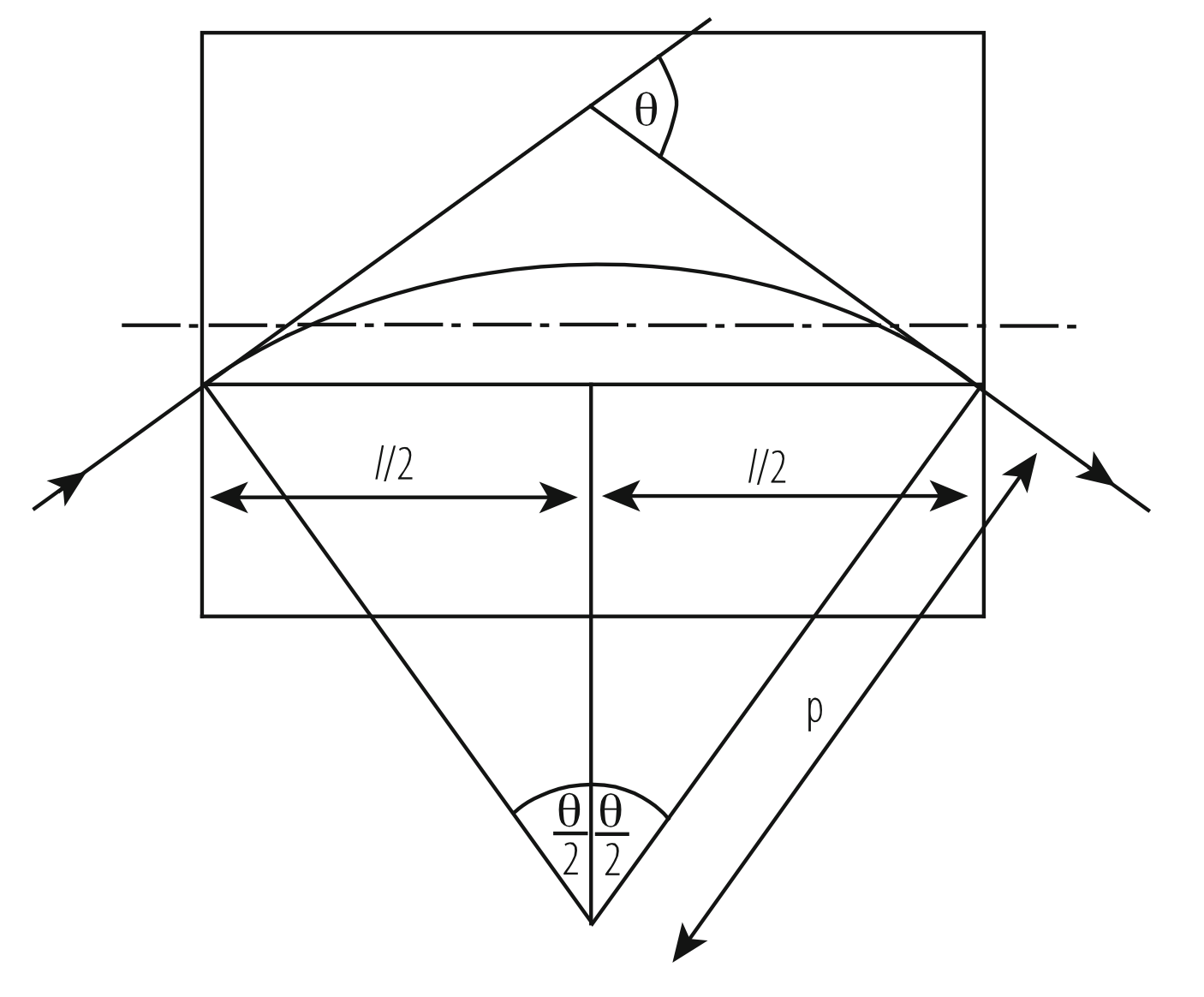}
  \end{minipage}
  \hspace{2cm}
  \begin{minipage}
  {0.3\textwidth}
    \centering
    \includegraphics[width=\linewidth]{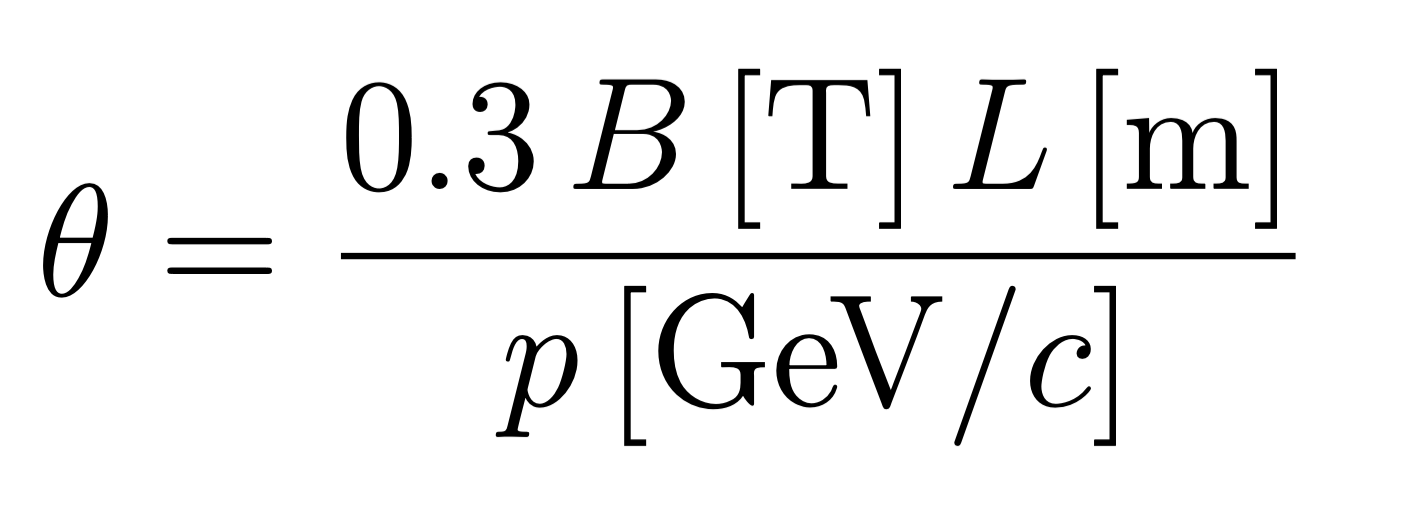}
  \end{minipage}
  \caption{\textbf{Left:} Schematic of charged-particle deflection in a magnet of length \(L\) \cite{}. \textbf{Right:} Angular deflection $\theta$ as a function of magnetic field strength $B$, particle momentum $p$, and length of the magnet $L$. The deflection $\theta$ varies linearly with $B$.}
  \label{fig:deflection_theory}
\end{figure}

\begin{figure}[h!]

    \centering
    \includegraphics[width=0.99\linewidth]{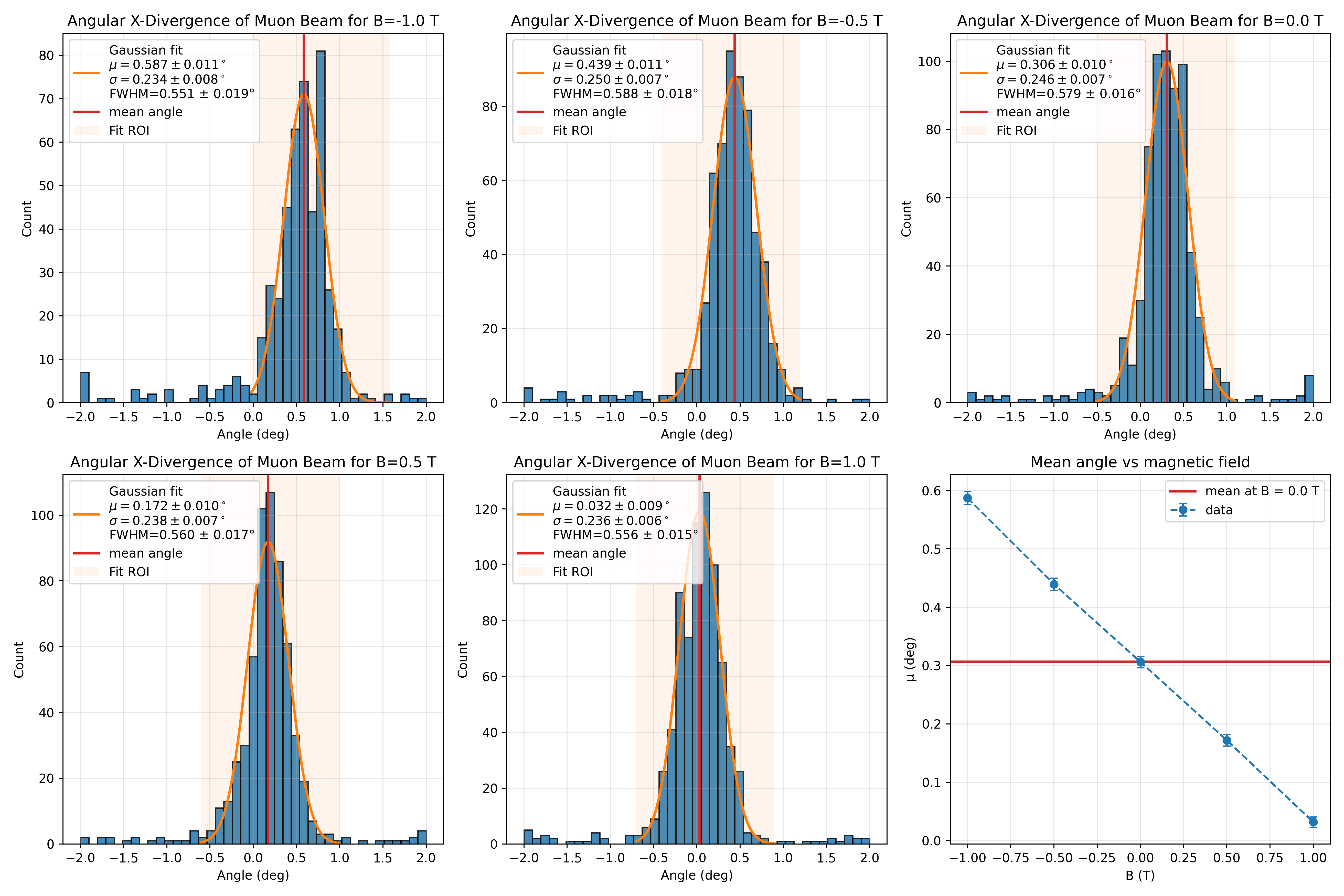}
    \caption{Results of track reconstruction and angular fitting of the muon beam. The histograms show the angular distributions in the \(x\)--\(z\) plane for different magnetic field strengths, with Gaussian fits used to extract the mean angle and beam divergence (FWHM). The plot on the bottom right summarises the mean angle as a function of the applied magnetic field, showing the expected linear dependence from theory, as described in figure \ref{fig:deflection_theory}.}
    \label{fig:divergence_magnet_scan}
\end{figure}

Based on the formula for angular deflection (figure \ref{fig:deflection_theory}) and taking the muon momentum as \(p = \SI[per-mode=symbol]{150}{\giga\electronvolt\per\momentumc}\), the slope of the linear fit in figure \ref{fig:delta_mu_results} yields an effective magnetic length of \(L = \SI{2.40(8)}{\metre}\). This agrees with the value of \(L \approx \SI{2.38}{\metre}\) calculated from the GOLIATH magnet description \cite{Rosenthal:2310483}. Expressed in radians, the fitted slope gives the angular deflection as a function of the magnetic field.

\begin{equation}
\theta(B) = \SI[per-mode=symbol]{4.80(16)}{\milli\radian\per\tesla} \cdot B
\end{equation}

Knowing this dependence, one can calculate the transverse displacement $\Delta x$ after a drift length $z$ using the small-angle approximation
\[
\Delta x \approx z \, \theta.
\]

At \(B = \SI{0.5}{\tesla}\), the fitted slope gives \(\theta = \SI{2.40(8)}{\milli\radian}\), which gives the expected displacements below.
\begin{equation}
\Delta x(z = \SI{0.10}{\metre}) = \SI{0.24(1)}{\milli\metre},
\end{equation}
\begin{equation}
\Delta x(z = \SI{5.0}{\metre}) = \SI{12.0(4)}{\milli\metre}.
\end{equation}

This measurement can be used to estimate beam deflections in future tests with the GOLIATH magnet for a given drift length \(z\) and magnetic field strength.

\subsection{Muon beam imaging at high frame rates}
\label{sec:hfpsmuons}

Further tests were conducted to evaluate the performance of the detector with the S710 camera for different acquisition rates.
These tests were conducted at the entrance to the beamline, where the beam profile was more concentrated.
At least three spills were recorded per frame rate and detector setting to allow for better statistics and assess reproducibility across recordings.

At frame rates above \SI{1000}{\hertz}, further processing is needed after cluster detection to remove residual noise.

Higher frame rates reduce pile-up, allowing overlapping clusters to be resolved as individual events. The analysis found \num{61775} clusters at \SI{24}{\hertz}, \num{117920} at \SI{500}{\hertz} and \num{168439} at \SI{1000}{\hertz}.

\begin{figure}[h!]
    \centering
    \begin{subfigure}{0.48\linewidth}
        \centering
        \includegraphics[width=\linewidth]{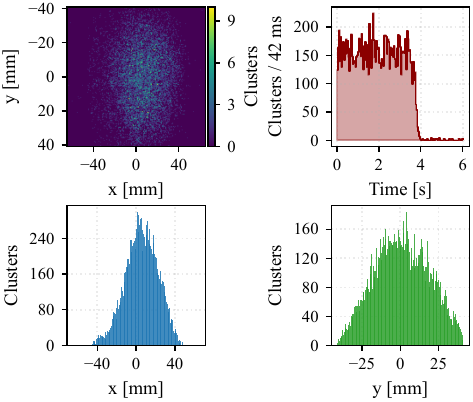}
        \caption{Recording of a muon spill at \SI{24}{\hertz} with beam profile.}
        \label{fig:muon_24_fps}
    \end{subfigure}
    \hfill
    \begin{subfigure}{0.48\linewidth}
       \centering
        \includegraphics[width=\linewidth]{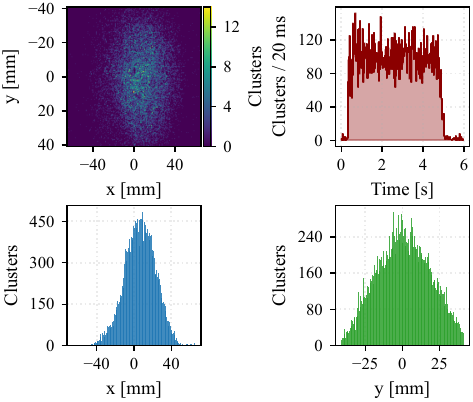}
        \caption{Recording of a muon spill at \SI{500}{\hertz} with beam profile.}
        \label{fig:muon_500_fps}
    \end{subfigure}

    \vspace{0.5em}

    \begin{subfigure}{0.48\linewidth}
        \centering
        \includegraphics[width=\linewidth]{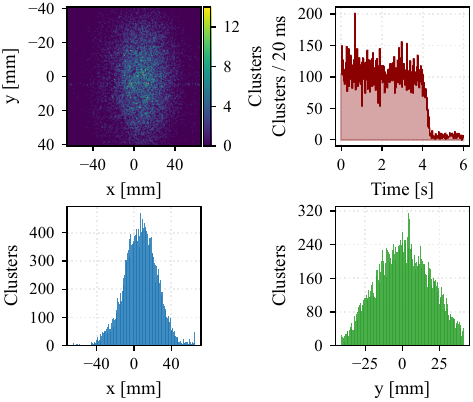}
        \caption{Recording of a muon spill at \SI{1000}{\hertz} with beam profile.}
        \label{fig:muon_1000_fps}
    \end{subfigure}
    \hfill
    \begin{subfigure}{0.48\linewidth}
        \centering
        \includegraphics[width=\linewidth]{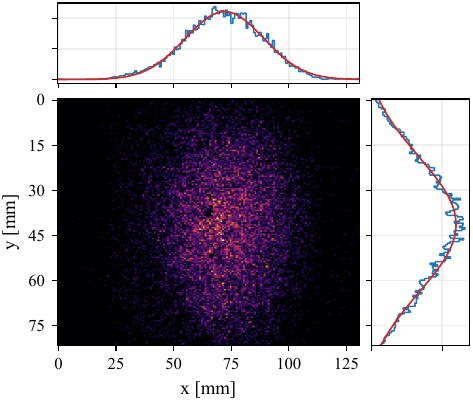}
        \caption{Close-up of the muon beam spot at \SI{500}{\hertz}.}
        \label{fig:muon_beamspot_500fps}
    \end{subfigure}

    \caption{Reconstruction of three \SI[per-mode=symbol]{150}{\giga\electronvolt\per\momentumc} muon beam spills using the event-by-event technique at acquisition frame rates of \SIlist{24;500;1000}{\hertz}, respectively. The beam profile is depicted as a 2D histogram of centroids in \(x\) and \(y\) of the detected ionisation clusters. The bin width in the time histogram is \SI{20}{\milli\second} at \SIlist{500;1000}{\hertz} and \SI{42}{\milli\second} at \SI{24}{\hertz}.}
    \label{fig:muon_beam_high_rate}
\end{figure}

\clearpage

\section{Discussion}
\label{sec:discussion}

The pixelated readout approach of optically read out MPGD-based detectors offers advantages for accurately visualising intricate dose distributions and beam features which may not be reproduced unambiguously from one-dimensional projections across different dimensions. The intensity values of pixels reflect the deposited dose at a given position in the image. Agreement with reference detectors such as ionisation chambers demonstrated the accuracy of the reconstructed dose. To improve dose monitoring capabilities, an ionisation chamber may be integrated into the detector by sharing the cathode between the amplification stage and an adjacent ionisation chamber.

Optical readout may be performed in event-by-event or integrated imaging modes. In event-by-event imaging, high frame rates are required. This requirement has limited the use of optical imaging, but advances in imaging sensors now enable event-by-event acquisition at kilohertz to megahertz frame rates. The integrated imaging approach can measure the total dose deposited during an exposure typically lasting milliseconds to seconds.

Undesirable optical effects were observed which may distort the reconstruction of beam profiles from acquired images. Such effects may be reduced by limiting the extent of the scintillating gas volume with the introduction of additional windows at the expense of an increased material budget. The optical windows may themselves scintillate or degrade under prolonged radiation exposure.
Irradiation can change the transmission spectrum of some windows, such as those made of soda-lime glass, reducing their transparency over time. Other materials, such as fused silica, are more resistant to radiation-induced effects \cite{Oliveira2021}.

\section{Conclusions}
\label{sec:conclusions}

An optically read out GEM prototype for beam monitoring with a low material budget was demonstrated. A thin mirror directed the scintillation light to a camera outside the beam path. The detector material in the beam corresponded to approximately \SI{680}{\micro\metre} of water-equivalent thickness and \SI{0.42}{\percent} of a radiation length.

For medical proton pencil beams, the integrated image intensity was proportional to the dose measured by a reference ionisation chamber over the range tested. The detector resolved the transverse dose distribution of a treatment-plan slice and reproduced the Bragg peak in a depth--dose scan. Primary scintillation reflected by the mirror was identified as a source of baseline distortion in the reconstructed beam profiles.

For high-energy muon and pion beams, fast optical readout resolved individual ionisation clusters and reconstructed the transverse profile and time evolution of beam spills. In the pion spill studied, the event-by-event and integrated profiles agreed in peak position and width, and the cluster count reached approximately \SI{90}{\percent} of the count recorded by the reference scintillators. Increasing the frame rate reduced pile-up in the muon data. With the detector oriented parallel to the beam, fits to individual muon tracks gave a deflection slope of \SI[per-mode=symbol]{4.80(16)}{\milli\radian\per\tesla} in the GOLIATH magnet, consistent with the expected linear dependence on magnetic field.

These measurements show that the same detector concept can provide integrated proton dose maps, beam profiles and track-based angular measurements while keeping the material in the beam path low.

\acknowledgments
The authors would like to express their gratitude to the team at Skandionkliniken for their support.

\bibliographystyle{JHEP}
 \bibliography{biblio.bib}

\end{document}